\documentclass[twocolumn]{openjournal}

\ifdefined\pdftrailerid
  \pdftrailerid{alma-narrowband-carrier-search-40pc}
\fi

\ifdefined\pdfsuppressptexinfo
\fi

\makeatletter
\AtBeginDocument{%
}
\makeatother

\usepackage[T1]{fontenc}
\usepackage{graphicx}
\usepackage{amsmath,amssymb}
\usepackage{hyperref}
\hypersetup{hidelinks,pdfauthor={Glenn J. White, Robin Dey},pdftitle={An Archival ALMA Search for Narrowband Radio Signals from Stars within 40 pc}}
\usepackage{array}
\usepackage{needspace}
\newcommand{\keepheading}{\needspace{6\baselineskip}}
\makeatletter
\@ifpackagelater{array}{2024/06/01}{%
  \def\oj@pboxfix{%
    \def\@startpbox##1{\unexpanded\expandafter{\expandafter\@startpbox@action\expandafter{##1}}}%
    \def\@startpbox@action##1{\unexpanded{\@startpbox@action{##1}}}%
    \let\@endpbox\relax\let\do@row@strut\relax\let\ar@align@mcell\relax}%
  \g@addto@macro\@mkpream@relax{\oj@pboxfix}}{}
\makeatother

\newcolumntype{P}[1]{>{\raggedright\arraybackslash}p{#1}}
\usepackage{booktabs}
\usepackage{rotating}
\usepackage{etoolbox}
\makeatletter
\patchcmd{\end@rotdblfloat}{\vbox to \textheight}%
  {\hsize\textwidth\linewidth\textwidth\vbox to \textheight}%
  {}{\ClassError{technosignatures}{rotating's \string\end@rotdblfloat\space
      could not be patched: the sideways ledger would print off the page}{}}
\makeatother

\submitted{}
\journalinfo{}
\makeatletter

\long\def\frontmatter@title@above{%
  \vspace*{-\headsep}\vspace*{\headheight}%
  \footnotesize
  {\footnotesize\textsc{\@journalinfo}}\par
  \par\vspace*{-\baselineskip}\vspace*{0.625in}%
}%
\makeatother

\makeatletter
\def\@pvlt{<}\def\@pvgt{>}\def\@pveq{=}
\def\@pvfirst#1#2\@nil{%
  \def\@pvA{#1}%
  \ifx\@pvA\@pvlt <#2%
  \else\ifx\@pvA\@pvgt >#2%
  \else\ifx\@pvA\@pveq =#2%
  \else =#1#2\fi\fi\fi}
\DeclareRobustCommand{\pv}[1]{p\,\expandafter\@pvfirst#1\@nil}
\makeatother
\shorttitle{An archival ALMA search for narrowband signals within 40\,pc}
\shortauthors{White \& Dey}
\newcommand{\NSystems}{83}
\newcommand{\NEB}{407}
\newcommand{\NCtrl}{512}
\newcommand{\PlxAdqlPct}{20}
\newcommand{\BenchDiam}{12}
\newcommand{\StageNullTrig}{5}
\newcommand{\HaystackFrac}{$6\times10^{-18}$}
\newcommand{\SfCensusGLim}{16}
\newcommand{\EvADrift}{+3182}
\newcommand{\EvADate}{2017 May 20}
\newcommand{\StTelHours}{302}
\newcommand{\YeLupName}{Gaia~DR3~6015967739554000768}
\newcommand{\QgCleanT}{6}
\newcommand{\QhNEbSearched}{27}
\newcommand{\QhNWinA}{12}
\newcommand{\QhNWinB}{132}
\newcommand{\YpNoLimitName}{HIP~10679}%
\providecommand{\ZqObsFirstYear}{}\renewcommand{\ZqObsFirstYear}{2013}%
\providecommand{\ZqObsLastYear}{}\renewcommand{\ZqObsLastYear}{2025}%
\providecommand{\ZqVerNumpy}{}\renewcommand{\ZqVerNumpy}{2.2.6}%
\providecommand{\ZqVerScipy}{}\renewcommand{\ZqVerScipy}{1.15.3}%
\providecommand{\ZqVerAstropy}{}\renewcommand{\ZqVerAstropy}{6.1.7}%
\providecommand{\ZqVerAstroquery}{}\renewcommand{\ZqVerAstroquery}{0.4.11}%
\providecommand{\ZqVerMatplotlib}{}\renewcommand{\ZqVerMatplotlib}{3.10.8}%
\providecommand{\ZqVerPandas}{}\renewcommand{\ZqVerPandas}{2.3.3}%
\providecommand{\RqBrightNWord}{}\renewcommand{\RqBrightNWord}{five} %
\providecommand{\RqThrH}{}\renewcommand{\RqThrH}{5.5} %
\providecommand{\KvGridCoef}{}\renewcommand{\KvGridCoef}{12}%
\providecommand{\KiFurHours}{}\renewcommand{\KiFurHours}{181}%
\providecommand{\KwBenchFracWord}{}\renewcommand{\KwBenchFracWord}{about a third}
\providecommand{\GwGridAccelRound}{}\renewcommand{\GwGridAccelRound}{3.6}
\providecommand{\GwDiscProposalWord}{}\renewcommand{\GwDiscProposalWord}{nine in ten}
\providecommand{\GwTopRatioWord}{}\renewcommand{\GwTopRatioWord}{fifty}
\space%
\newcommand{\JlBenchEirp}{5.9\times10^{14}}%
\newcommand{\JlCovFineGHz}{47.7}%
\newcommand{\JlTabFurEB}{211}%
\newcommand{\JlTabFurCoarse}{667}%
\newcommand{\JlTabFurSys}{43}%
\newcommand{\JlTabFurStars}{43}%
\newcommand{\JlTabBrightHours}{9}%
\newcommand{\JlULEpsEri}{3.6\times10^{13}}%
\providecommand{\JoBrNStars}{}\renewcommand{\JoBrNStars}{5}%
\providecommand{\JoBrNSysNew}{}\renewcommand{\JoBrNSysNew}{1}%
\providecommand{\JoFomCName}{}\renewcommand{\JoFomCName}{LP~876-10}%
\providecommand{\JoBenchEta}{}\renewcommand{\JoBenchEta}{0.7}%
\providecommand{\JoEeBenchKWRound}{}\renewcommand{\JoEeBenchKWRound}{60}%
\providecommand{\UvHdOneThreeNineRingN}{}\renewcommand{\UvHdOneThreeNineRingN}{24}%
\providecommand{\UvHdOneThreeNineRingHit}{}\renewcommand{\UvHdOneThreeNineRingHit}{13}%
\providecommand{\UlEvTint}{}\renewcommand{\UlEvTint}{10}%
\providecommand{\UlEvIntPerRow}{}\renewcommand{\UlEvIntPerRow}{25}%
\providecommand{\UlLineFigIntPerRow}{}\renewcommand{\UlLineFigIntPerRow}{5}%
\providecommand{\UoHzNSysCap}{}\renewcommand{\UoHzNSysCap}{Seven}%
\providecommand{\UwBetPicBWord}{}\renewcommand{\UwBetPicBWord}{two-thirds}%
\providecommand{\WvOwStarWin}{}\renewcommand{\WvOwStarWin}{119}%
\providecommand{\WvFigEightDvA}{}\renewcommand{\WvFigEightDvA}{0.64}%
\providecommand{\WvFigEightDvB}{}\renewcommand{\WvFigEightDvB}{0.42}%
\providecommand{\WvFigEightDvC}{}\renewcommand{\WvFigEightDvC}{0.16}%
\providecommand{\WwHostRatioWord}{}\renewcommand{\WwHostRatioWord}{ten}%
\providecommand{\BenchDiam}{}\renewcommand{\BenchDiam}{12}
\providecommand{\BenchFreqGHz}{}\renewcommand{\BenchFreqGHz}{230}
\providecommand{\MaskHalfKms}{}\renewcommand{\MaskHalfKms}{50}
\newcommand{\HlFineMaxMHz}{2}
\newcommand{\QnSfWin}{128}%
\newcommand{\QnSfFields}{85}%
\newcommand{\QnWinFine}{403}%
\newcommand{\QnStars}{89}%
\providecommand{\PnMaskEuMax}{}\renewcommand{\PnMaskEuMax}{150}%
\providecommand{\PnMaskMedPct}{}\renewcommand{\PnMaskMedPct}{12}%
\providecommand{\PnTellRadMHz}{}\renewcommand{\PnTellRadMHz}{62.5}%
\providecommand{\PlBSixGHz}{}\renewcommand{\PlBSixGHz}{64}%
\providecommand{\PlCovWidthMed}{}\renewcommand{\PlCovWidthMed}{1.7}%
\providecommand{\PlMedLim}{}\renewcommand{\PlMedLim}{1.7\times10^{15}}%
\providecommand{\PlTrRatioMin}{}\renewcommand{\PlTrRatioMin}{1.15}%
\providecommand{\PlAcSixChanMHz}{}\renewcommand{\PlAcSixChanMHz}{15.6}%
\providecommand{\PlTrigT}{}\renewcommand{\PlTrigT}{5}%
\providecommand{\PlBeamFloor}{}\renewcommand{\PlBeamFloor}{0.22}%
\providecommand{\PlNSysData}{}\renewcommand{\PlNSysData}{83}%
\providecommand{\PlNSysLim}{}\renewcommand{\PlNSysLim}{60}%
\providecommand{\PlNSysLowOnly}{}\renewcommand{\PlNSysLowOnly}{22}%
\providecommand{\PzBlSqrtChan}{}\renewcommand{\PzBlSqrtChan}{420}%
\providecommand{\PzMybDminPc}{}\renewcommand{\PzMybDminPc}{234}%
\providecommand{\PzMybLoGHz}{}\renewcommand{\PzMybLoGHz}{25}%
\providecommand{\PzMybHiGHz}{}\renewcommand{\PzMybHiGHz}{50}%
\providecommand{\PzCasaVer}{}\renewcommand{\PzCasaVer}{6.7.0.31}%
\providecommand{\PkLupusFeatOffset}{}\renewcommand{\PkLupusFeatOffset}{20}%
\providecommand{\PwTrRatioMid}{}\renewcommand{\PwTrRatioMid}{1.18}%
\providecommand{\PwMedOverArecibo}{}\renewcommand{\PwMedOverArecibo}{90}%
\newcommand{\AeEpsOffLo}{17.4}%
\newcommand{\AeEpsOffHi}{18.0}%
\newcommand{\AeEpsA}{0.27}%
\providecommand{\AzBlN}{}\renewcommand{\AzBlN}{19}%
\providecommand{\AzBlSnr}{}\renewcommand{\AzBlSnr}{5}%
\providecommand{\AzGainRefGHz}{}\renewcommand{\AzGainRefGHz}{230}%
\providecommand{\AwLowCohCut}{}\renewcommand{\AwLowCohCut}{0.6}%
\providecommand{\BvOrbN}{}\renewcommand{\BvOrbN}{400}%
\providecommand{\BvOrbFalseWord}{}\renewcommand{\BvOrbFalseWord}{one time in twenty}%
\providecommand{\BvTwaSecDays}{}\renewcommand{\BvTwaSecDays}{11}%
\providecommand{\BbVtwoNu}{}\renewcommand{\BbVtwoNu}{216}%
\providecommand{\BlGainTwoThirty}{}\renewcommand{\BlGainTwoThirty}{5,900}%
\providecommand{\BlBlRatioMed}{}\renewcommand{\BlBlRatioMed}{2,300}%
\providecommand{\BlFineNSys}{}\renewcommand{\BlFineNSys}{60}%
\providecommand{\BlAllNSys}{}\renewcommand{\BlAllNSys}{83}%
\providecommand{\BlCoarseWinTabOne}{}\renewcommand{\BlCoarseWinTabOne}{1,259}%
\providecommand{\BxContMean}{}\renewcommand{\BxContMean}{0.93}%
\providecommand{\BxContSE}{}\renewcommand{\BxContSE}{0.05}%
\providecommand{\BxContOffPct}{}\renewcommand{\BxContOffPct}{7}%
\providecommand{\BxCohRatioMax}{}\renewcommand{\BxCohRatioMax}{3.8}%
\providecommand{\BtLineNTransMol}{}\renewcommand{\BtLineNTransMol}{106}%
\providecommand{\BtLineNRecombWord}{}\renewcommand{\BtLineNRecombWord}{five}%
\providecommand{\BtLupusNObs}{}\renewcommand{\BtLupusNObs}{three}%
\providecommand{\YvTwaDv}{}\renewcommand{\YvTwaDv}{$-$2.5}%
\providecommand{\YvRepHdbN}{}\renewcommand{\YvRepHdbN}{210}%
\providecommand{\YvRepVegaN}{}\renewcommand{\YvRepVegaN}{385}%
\providecommand{\YvRepVegaNobs}{}\renewcommand{\YvRepVegaNobs}{11}%
\newcommand{\YfDriftLtOnePct}{93}%
\newcommand{\YlEpsEriOverAreciboWord}{about twice}%
\newcommand{\YlShortOnSourceMin}{5}%
\providecommand{\YxEbResp}{}\renewcommand{\YxEbResp}{0.36}%
\providecommand{\YxEbSep}{}\renewcommand{\YxEbSep}{0.9}%
\providecommand{\YxEbDate}{}\renewcommand{\YxEbDate}{2019 December 22}%
\providecommand{\YxEpsCoh}{}\renewcommand{\YxEpsCoh}{0.98}%
\providecommand{\YxNFineBandSeven}{}\renewcommand{\YxNFineBandSeven}{26}%
\providecommand{\YxNFine}{}\renewcommand{\YxNFine}{60}%
\providecommand{\YxEpsBeamPct}{}\renewcommand{\YxEpsBeamPct}{14}%
\providecommand{\YgNPlanet}{}\renewcommand{\YgNPlanet}{53}%
\providecommand{\YgNPlanetNinety}{}\renewcommand{\YgNPlanetNinety}{44}%
\providecommand{\YgNeaAccess}{}\renewcommand{\YgNeaAccess}{2026 December 27}%
\providecommand{\YgAStarRatioWord}{}\renewcommand{\YgAStarRatioWord}{seventeen}%
\providecommand{\YgAStarNWord}{}\renewcommand{\YgAStarNWord}{five}%
\providecommand{\YgAreciboEirp}{}\renewcommand{\YgAreciboEirp}{2\times10^{13}}%
\providecommand{\YgAreciboGHz}{}\renewcommand{\YgAreciboGHz}{2.38}%
\providecommand{\YhEpsUL}{}\renewcommand{\YhEpsUL}{3.6}%
\providecommand{\YhEpsStarT}{}\renewcommand{\YhEpsStarT}{4.46}%
\providecommand{\YhEpsNctrl}{}\renewcommand{\YhEpsNctrl}{512}%
\providecommand{\YhEpsNctrlGe}{}\renewcommand{\YhEpsNctrlGe}{147}%
\providecommand{\YhEpsNinj}{}\renewcommand{\YhEpsNinj}{4\,000}%
\providecommand{\YhEpsSpanMin}{}\renewcommand{\YhEpsSpanMin}{64}%
\providecommand{\YhEpsSigma}{}\renewcommand{\YhEpsSigma}{0.75}%
\providecommand{\YhEpsDmaxKHz}{}\renewcommand{\YhEpsDmaxKHz}{2.8}%
\providecommand{\YhEpsNdrift}{}\renewcommand{\YhEpsNdrift}{45}%
\providecommand{\YhCapEpsWalk}{}\renewcommand{\YhCapEpsWalk}{$\epsilon$~Eri followed through the search, in the window that sets its limit (a single observation of \YhEpsSpanMin{}~min). (a)~The spectrum at the star with no drift applied. The shaded band round the CO(2--1) line is left out of the search. (b)~The dynamic spectrum with one synthetic carrier added at the power recovered nine times in ten. The dashed lines enclose its trial path. (c)~The largest $T$ in the window at each of the \YhEpsNctrl{} blank-sky positions. The star reaches $T = \YhEpsStarT$, which \YhEpsNctrlGe{} positions equal or exceed. (d)~The fraction of \YhEpsNinj{} synthetic carriers recovered at $T \geq 6$ against their EIRP. The nine-in-ten point, \YhEpsUL$\times10^{13}$\,W, is the limit.}%
\providecommand{\YwNreoWord}{}\renewcommand{\YwNreoWord}{five}%
\providecommand{\YwCoarseRatioWord}{}\renewcommand{\YwCoarseRatioWord}{five}%
\providecommand{\YhEpsNinj}{}\renewcommand{\YhEpsNinj}{4,000}%
\newcommand{\ZrTwaRotN}{400}
\providecommand{\ZkNoFreqWin}{}\renewcommand{\ZkNoFreqWin}{99}%
\newcommand{\ZsAcenAUl}{1.2\times10^{13}}%
\newcommand{\ZsAcenBUl}{1.3\times10^{13}}%
\newcommand{\ZsTFiveFivePct}{8}%
\newcommand{\ZsTrappistUlRound}{2}%
\newcommand{\ZsTrappistFreq}{347}%
\providecommand{\ZhPredNWord}{}\renewcommand{\ZhPredNWord}{five}%
\providecommand{\ZhPredLowPctLo}{}\renewcommand{\ZhPredLowPctLo}{16}%
\providecommand{\ZhPredLowPctHi}{}\renewcommand{\ZhPredLowPctHi}{19}%
\providecommand{\ZhFluxPctBSixSeven}{}\renewcommand{\ZhFluxPctBSixSeven}{5}%
\providecommand{\ZgGLim}{}\renewcommand{\ZgGLim}{16}%
\providecommand{\ZgNFaintGood}{}\renewcommand{\ZgNFaintGood}{3,500}%
\providecommand{\ZgNNoRVWordCap}{}\renewcommand{\ZgNNoRVWordCap}{Three}%
\providecommand{\ZgLupCloudOff}{}\renewcommand{\ZgLupCloudOff}{2}%
\providecommand{\ZoConvFive}{3.3}%
\providecommand{\ZoConvTen}{1.6}%
\providecommand{\ZyTauCetGHz}{}\renewcommand{\ZyTauCetGHz}{231}%
\providecommand{\ZySnrMargot}{}\renewcommand{\ZySnrMargot}{10}%
\providecommand{\ZySnrMason}{}\renewcommand{\ZySnrMason}{5}%
\providecommand{\ZyCarrDef}{}\renewcommand{\ZyCarrDef}{a signal far narrower than any natural line}%
\newcommand{\UtNullRPct}{43}%
\newcommand{\UtNullCPct}{18}%
\newcommand{\UtThrT}{6.3}%
\newcommand{\UtThrTzero}{2.5}%
\newcommand{\UtAntNant}{43}
\newcommand{\UtAntOffBeams}{0.7}
\newcommand{\UtAntDir}{west-north-west}
\newcommand{\UtAntErrBeams}{0.09}
\providecommand{\UkThinMainPctLo}{}\renewcommand{\UkThinMainPctLo}{5.3}%
\providecommand{\UkThinMainPctHi}{}\renewcommand{\UkThinMainPctHi}{15}%
\providecommand{\UkNoncoNWordCap}{}\renewcommand{\UkNoncoNWordCap}{Three}%
\providecommand{\UkNoncoLoboMaxStar}{}\renewcommand{\UkNoncoLoboMaxStar}{HD~161868}%
\providecommand{\UkHdSixRepObsWord}{}\renewcommand{\UkHdSixRepObsWord}{seven}%
\providecommand{\UkTabFineFiveObs}{}\renewcommand{\UkTabFineFiveObs}{31}%
\providecommand{\UkTabFineFiveExpLo}{}\renewcommand{\UkTabFineFiveExpLo}{26.7}%
\providecommand{\UkTabFineFiveExpHi}{}\renewcommand{\UkTabFineFiveExpHi}{35.3}%
\providecommand{\UkTabFineHalfObs}{}\renewcommand{\UkTabFineHalfObs}{6}%
\providecommand{\UkTabFineHalfExpLo}{}\renewcommand{\UkTabFineHalfExpLo}{2.6}%
\providecommand{\UkTabFineHalfExpHi}{}\renewcommand{\UkTabFineHalfExpHi}{3.5}%
\providecommand{\UkTabFineWin}{}\renewcommand{\UkTabFineWin}{384}%
\providecommand{\UkTabCoarseFiveObs}{}\renewcommand{\UkTabCoarseFiveObs}{0}%
\providecommand{\UkTabCoarseFiveExpLo}{}\renewcommand{\UkTabCoarseFiveExpLo}{0.1}%
\providecommand{\UkTabCoarseFiveExpHi}{}\renewcommand{\UkTabCoarseFiveExpHi}{0.2}%
\providecommand{\UkTabCoarseHalfObs}{}\renewcommand{\UkTabCoarseHalfObs}{0}%
\providecommand{\UkTabCoarseHalfExpLo}{}\renewcommand{\UkTabCoarseHalfExpLo}{0.0}%
\providecommand{\UkTabBrightFiveObs}{}\renewcommand{\UkTabBrightFiveObs}{1}%
\providecommand{\UkTabBrightFiveExpLo}{}\renewcommand{\UkTabBrightFiveExpLo}{0.0}%
\providecommand{\UkTabBrightFiveExpHi}{}\renewcommand{\UkTabBrightFiveExpHi}{1.2}%
\providecommand{\UkTabBrightHalfObs}{}\renewcommand{\UkTabBrightHalfObs}{1}%
\providecommand{\UkTabBrightHalfExpLo}{}\renewcommand{\UkTabBrightHalfExpLo}{0.0}%
\providecommand{\UkTabBrightHalfExpHi}{}\renewcommand{\UkTabBrightHalfExpHi}{0.1}%
\providecommand{\UkTabBrightWin}{}\renewcommand{\UkTabBrightWin}{143}%
\providecommand{\UkTabFreeFiveObs}{}\renewcommand{\UkTabFreeFiveObs}{3}%
\providecommand{\UkTabFreeFiveExpLo}{}\renewcommand{\UkTabFreeFiveExpLo}{3.1}%
\providecommand{\UkTabFreeHalfObs}{}\renewcommand{\UkTabFreeHalfObs}{1}%
\providecommand{\UkTabFreeHalfExpLo}{}\renewcommand{\UkTabFreeHalfExpLo}{0.5}%
\providecommand{\UkTabFreeWin}{}\renewcommand{\UkTabFreeWin}{128}%
\providecommand{\UkFineAllWin}{}\renewcommand{\UkFineAllWin}{403}%
\providecommand{\UkFineLineWinWord}{}\renewcommand{\UkFineLineWinWord}{nineteen}%
\newcommand{\UsCombExp}{2.2}%
\newcommand{\UsPNinetyFive}{1.9\times10^{15}}%
\newcommand{\UsFineCombNonePct}{57}%
\newcommand{\UsGtwoBUl}{5.9\times10^{13}}%
\newcommand{\UsAllWidthMed}{6.9}%
\providecommand{\UhLowCohNWordCap}{}\renewcommand{\UhLowCohNWordCap}{Six}%
\providecommand{\UhMedFineCone}{}\renewcommand{\UhMedFineCone}{1.5\times10^{15}}%
\providecommand{\UhMaxCohFactor}{}\renewcommand{\UhMaxCohFactor}{4.1}%
\providecommand{\UgSheikhFactor}{}\renewcommand{\UgSheikhFactor}{17}%
\providecommand{\UgMasonOneGHz}{}\renewcommand{\UgMasonOneGHz}{4}%
\providecommand{\UgGridMargin}{}\renewcommand{\UgGridMargin}{3}%
\providecommand{\UyNinety}{}\renewcommand{\UyNinety}{90}%
\providecommand{\UyGainLowGHz}{}\renewcommand{\UyGainLowGHz}{3}%
\providecommand{\UyProxWord}{}\renewcommand{\UyProxWord}{about three}%
\providecommand{\UyBarnWolfWord}{}\renewcommand{\UyBarnWolfWord}{more than ten}%
\providecommand{\UyFourOfFiveWord}{}\renewcommand{\UyFourOfFiveWord}{four}%
\providecommand{\UyNWithinFive}{}\renewcommand{\UyNWithinFive}{16}%
\providecommand{\UyPosAudPc}{}\renewcommand{\UyPosAudPc}{10}%
\providecommand{\UyBThreeLo}{}\renewcommand{\UyBThreeLo}{84}%
\providecommand{\UyBThreeHi}{}\renewcommand{\UyBThreeHi}{116}%
\providecommand{\UyBSixLo}{}\renewcommand{\UyBSixLo}{211}%
\providecommand{\UyBSixHi}{}\renewcommand{\UyBSixHi}{275}%
\providecommand{\UyBSevenHi}{}\renewcommand{\UyBSevenHi}{373}%
\providecommand{\UyNeedLines}{}\renewcommand{\UyNeedLines}{12}%
\providecommand{\UyOneInTen}{}\renewcommand{\UyOneInTen}{one time in ten}%
\usepackage{enumitem}

\extrafloats{80}
\newcommand{\DeyAffil}{OpenKalki, P73 CIT Road, Entally, Kolkata 700014, West Bengal, India}
\makeatletter\def\fnum@figure{{\footnotesize{\@eapj@cap@font~~\mbox{\@eapj@figname~\thefigure.}~}}}\makeatother
\let\epsilon\varepsilon
\begin{document}

\newcommand{\PaperTitle}{An Archival ALMA Search for Narrowband Radio Signals
from Stars within 40\,pc}
\title{\PaperTitle}

\author{Glenn J. White\altaffilmark{1,2} and Robin Dey\altaffilmark{3}}
\altaffiltext{1}{School of Physical Sciences, The Open University, Walton Hall, Milton Keynes, MK7 6AA, UK; glenn.white@open.ac.uk}
\altaffiltext{2}{RAL Space, STFC Rutherford Appleton Laboratory, Harwell Campus, Didcot, OX11 0QX, UK}
\altaffiltext{3}{\DeyAffil; openkalki@proton.me; ORCID \mbox{0009-0008-5169-2461}}

\begin{abstract}
We searched archival ALMA spectra of \BlAllNSys{} stellar systems within 40\,pc for narrowband radio signals, including signals that
drift in frequency as a transmitter on a planet would, and found none that we can attribute to a transmitter. The observations sample
parts of ALMA Bands 3--10, between 90 and 875\,GHz. The brightest features are carbon monoxide in the debris disc of $\beta$~Pic and in
distant interstellar clouds, and a feature towards TWA~3A that cannot be told apart from the carbon monoxide of its disc. The strongest of
the remaining features are slightly more numerous than noise predicts, but none returned in the \YwNreoWord{} systems that were observed
further times. For the \BlFineNSys{} systems observed with fine channels, a steady transmitter beamed at the Earth would need a median
equivalent isotropic radiated power (EIRP) of $\PlMedLim$\,W for us to recover it nine times in ten, about three times the EIRP of a
\BenchDiam\,m dish fed with a megawatt. Towards $\epsilon$~Eri the limit is \YlEpsEriOverAreciboWord{} the EIRP of the Arecibo planetary
radar. Towards $\alpha$~Cen~A and B it is below that of Arecibo, but it comes from coarse channels, in which a peak would still need
confirmation. If every system beamed a steady carrier at us at a random frequency in ALMA Band~6 (\UyBSixLo--\UyBSixHi\,GHz), we would
have expected at least one candidate, at 95 per cent confidence, above $\UsPNinetyFive$\,W, mostly in coarse channels. We examined a
median of only \UsAllWidthMed\,GHz per system, so most of the millimetre spectrum of even the nearest stars remains unexplored.
\end{abstract}

\section{Introduction}\label{sec:intro}

\begin{figure*}[t]
\centering
\begin{minipage}[b]{\columnwidth}\centering
\includegraphics[width=\columnwidth]{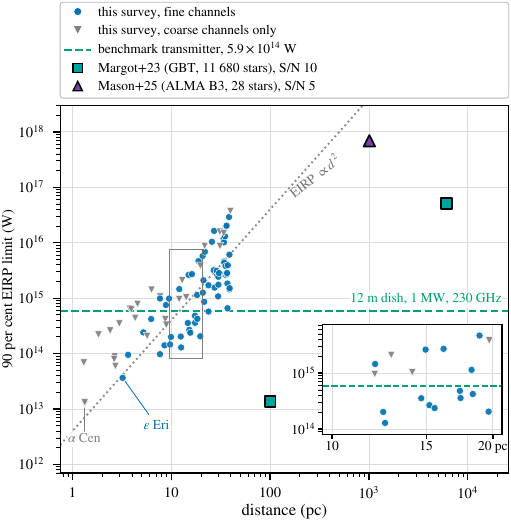}\\
{\footnotesize (a)}
\end{minipage}\hfill
\begin{minipage}[b]{\columnwidth}\centering
\includegraphics[width=\columnwidth]{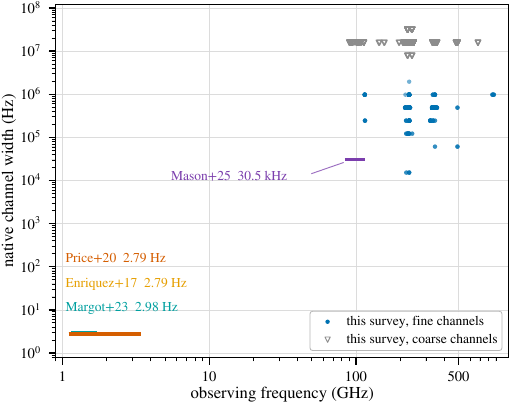}\\
{\footnotesize (b)}
\end{minipage}
\caption{This survey compared with other published technosignature searches. (a)~The 90 per cent limit on EIRP against distance for each
system (Section~\ref{sec:sensitivity}), in blue where it has fine channels and in grey where it has coarse channels only. The bright
stars with their own limits (Section~\ref{sec:sample}) are included. The inset enlarges the systems between 10 and 20\,pc, and the
dashed line marks the benchmark dish. The two squares are the limits \citet{Margot2023} quote from the Green Bank Telescope (GBT)
for transmitters at 100\,pc and 6.1\,kpc, and the triangle is \citet{Mason2025}. These published points mark the power that reaches a signal-to-noise ratio (S/N) of
\ZySnrMargot{} and \ZySnrMason{} respectively. Ours mark the power recovered nine times in ten, which is typically \ZoConvTen{} and
\ZoConvFive{} times higher than those two thresholds. (b)~Native
channel width, as delivered by the correlator, of every searched window against observing frequency.}
\label{fig:context}
\end{figure*}

The Atacama Large Millimeter/submillimeter Array (ALMA) has spent thousands of hours observing dusty discs and young planetary systems,
and many of these fields contain a nearby star. Had one of those stars hosted a transmitter beamed towards the Earth, at a
frequency and a time that ALMA happened to observe, the archive would hold a record of it. The public data are therefore a free,
if haphazard, search for technosignatures, the detectable signs of technology \citep{Sheikh2020,SETIreview2025}, in a part of
the radio spectrum that has hardly been examined.

Narrowband carriers are the natural target. A carrier, \ZyCarrDef, puts a transmitter's power into a bandwidth that
collects very little noise, and a dish of a given size has far more gain at millimetre than at centimetre
wavelengths. The interplanetary plasma hardly broadens such a carrier. Broadening in the wind of the host star falls steeply
with frequency and is negligible at ALMA's channel widths \citep{GajjarBrown2026}. \citet{Mason2026} argue that directed
links at high data rates are best placed at millimetre and submillimetre wavelengths, where both the gain and the usable
bandwidth are larger. A transmitter on the ground of an Earth-like planet would also be confined to the atmospheric windows
between the oxygen and water lines, which is where ALMA's receiver bands lie \citep{ALMAHandbook}. The Earth itself already
radiates in these windows, through the cloud-profiling radars of meteorological satellites \citep{CloudSat2002,EarthCARE2023}.

The high gain has a price. Millimetre receivers are noisier than centimetre ones, and a narrow beam has to be pointed at the
Earth while ALMA is watching. We therefore give every limit as an equivalent isotropic radiated power (EIRP), the power that an
antenna radiating equally in all directions would need to produce the same flux density at the Earth.

Since the proposals of \citet{CocconiMorrison1959} and \citet{Drake1960}, almost all searches for artificial radio signals have
been made at centimetre wavelengths. Breakthrough Listen and others have searched many nearby stars there for drifting carriers
\citep{Tarter2001,Enriquez2017,Price2020,Margot2023}, and by 2018 the searches considered by \citet{Wright2018} had together
covered about \HaystackFrac{} of their space of transmitter properties. The millimetre band has received far less attention.
\citet{Steffes1994} and \citet{Mauersberger1996} observed a few dozen stars at single millimetre frequencies, with no allowance
for drift, and four of their stars, $\tau$~Cet, $\epsilon$~Eri, HD~69830 and Vega, are also searched here. ALMA data have been
searched in Band~3 towards distant stars in calibrator fields \citep{Mason2025}, and the Karl G. Jansky Very Large Array has
searched stars at \PzMybLoGHz--\PzMybHiGHz\,GHz, the nearest of them at \PzMybDminPc\,pc \citep{Myburgh2026}. As far as we know,
this is the first millimetre search of nearby stars in which the data are summed along trial drift rates.

Our stars are those that ALMA happened to observe, most of them for their debris discs. What the archive offers is depth towards
individual nearby stars, among them $\alpha$~Cen, $\epsilon$~Eri, $\tau$~Cet and Vega. What it lacks is
breadth, since only a narrow part of the spectrum was recorded towards any one star, usually for less than an hour.
Fig.~\ref{fig:context} places our survey among earlier searches.

Towards each star we search the spectrum for narrow signals that drift in frequency, and run the same search on the blank sky
beside the star to learn what noise alone produces. To find the faintest transmitter that the search would have caught, we add
synthetic carriers to the data and search again. We ask four questions:
\begin{enumerate}[label=(\roman*),leftmargin=*,itemsep=0pt,topsep=2pt]
\item Did ALMA record any narrowband signal that we can attribute to an artificial transmitter?
\item If not, how powerful would such a transmitter beamed at the Earth have had to be for us to detect it, star by star?
\item How much of the spectrum did we search, and what does that say about how common such transmitters can be?
\item How do these millimetre limits compare with centimetre searches of the same stars?
\end{enumerate}
Section~\ref{sec:sample} describes the stars and the data, and Section~\ref{sec:method} follows one star, $\epsilon$~Eri, through
the search. Sections~\ref{sec:results} to~\ref{sec:discussion} take the four questions in turn, and Section~\ref{sec:conclusions}
gives the answers in brief.
\section{The stars and the data}\label{sec:sample}

\begin{table*}[t]
\centering
\footnotesize
\caption{The data. The observations compared with blank sky were made between \ZqObsFirstYear{} and \ZqObsLastYear. Hours are
on-source time, with each EB counted once. Every row is searched in the same way.}
\label{tab:datasets}
\begin{tabular}{@{}lrrrr@{}}
\hline
Data set & EBs & Spectral windows & Stars / systems & Hours \\
 & & (fine / coarse) & & \\
\hline
Observations searched for features & \NEB & \QnWinFine{} / \BlCoarseWinTabOne & \QnStars{} / \NSystems & \StTelHours \\
Other observations of the same stars & \JlTabFurEB & \WvOwStarWin{} / \JlTabFurCoarse & \JlTabFurStars{} / \JlTabFurSys & \KiFurHours \\
Fields without a nearby star & \QnSfFields & \QnSfWin{} / -- & -- & -- \\
Bright stars without a Gaia parallax & \QhNEbSearched & \QhNWinA{} / \QhNWinB & \JoBrNStars{} / \JoBrNSysNew & \JlTabBrightHours \\
\hline
\multicolumn{5}{@{}p{0.95\textwidth}@{}}{\rule{0pt}{2.7ex}Among the bright stars only Vega adds a new system. The second row holds further observations of the same stars, used to see whether a signal returns. They also contribute to the limits.\rule[-1.2ex]{0pt}{0pt}} \\
\hline
\end{tabular}
\end{table*}
\space%

A star enters the sample if Gaia~DR3 places it within 40\,pc with a parallax measured to better than \PlxAdqlPct\,per cent
\citep{GaiaDR3}, if it is brighter than $G=\ZgGLim$, and if a public ALMA execution block (EB, one continuous observation) covered
its position at no less than \PlBeamFloor{} of the on-axis sensitivity (the primary-beam response at the star). Beyond that the
Gaussian model of the primary beam is unreliable. We count systems rather than stars, so that a bound group counts once however many of its stars were observed. The magnitude limit, that of the Gaia list we matched
against the archive, leaves out about \ZgNFaintGood{} fainter objects within 40\,pc, most of them the coolest M and L~dwarfs or white
dwarfs. Of the stars that meet these rules, \PlNSysData{} systems
have ALMA data (Table~\ref{tab:datasets}).
One of them, the M~dwarf \YeLupName, lies by chance in fields aimed at the Lupus clouds, and we call it the Lupus star.

Most windows lie in ALMA Band~3 (\UyBThreeLo--\UyBThreeHi\,GHz), Band~6 (\UyBSixLo--\UyBSixHi\,GHz) or
Band~7 (\UyBSixHi--\UyBSevenHi\,GHz). The spectral windows are of two kinds. Fine-channel windows have channels narrow enough, no wider than \HlFineMaxMHz\,MHz, to follow a drifting
carrier, and come from both the 12\,m array and the 7\,m Atacama Compact Array. The other windows have channels too coarse to
follow one, and we search them for a steady excess in one channel. In \BlFineNSys{} systems at least one fine-channel window
sets a limit, and we call them the fine-channel sample. The other \PlNSysLowOnly{} systems,
among them Proxima Centauri, Barnard's Star and Wolf~359, were observed only with coarse channels. A further system,
\YpNoLimitName, has fine channels only inside the bands around molecular lines that the search leaves out, so its limit is
from coarse channels.

We used \NEB{} observations to look for signals. Another \JlTabFurEB{} observations of the same stars, searched in the same way, show
whether a signal seen once returned (Section~\ref{sec:peaks}). Part of this second set was reserved at random before the search, and the
rest was added afterwards. Both sets contribute to the limits and to the frequency coverage. Public observations of extragalactic fields
show what the search finds where no nearby star can transmit.

\begin{figure}[tb]
\centering
\includegraphics[width=\columnwidth]{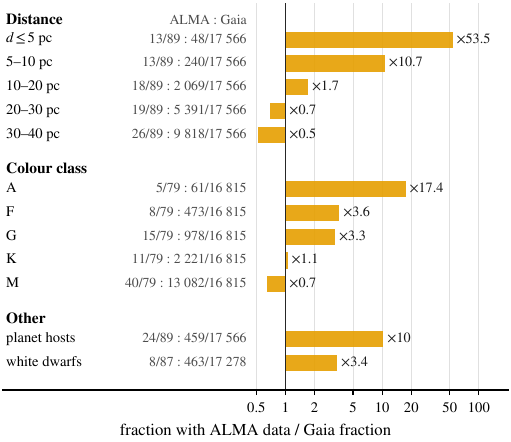}
\caption{How the archive selected the sample. Each bar is the share of a class among the stars with ALMA data divided by its share
among the Gaia~DR3 stars within 40\,pc with $G<\SfCensusGLim$, counting a star only where its class is known. Every row counts
stars, including those with only coarse channels. The numbers give the stars with ALMA data and the Gaia stars in each class.
Colour classes are bins in Gaia BP$-$RP colour. The stars within five parsecs include G~272-61~B but not
$\alpha$~Cen~A and B or Sirius~A, which lack Gaia parallaxes (Section~\ref{sec:sample}).}
\label{fig:selection}
\end{figure}

The stars were not chosen at random, since \GwDiscProposalWord{} were targets of debris-disc or planet-formation proposals.
Fig.~\ref{fig:selection} compares the sample with the Gaia stars that meet the same cuts. The nearest stars are over-represented by
up to a factor of about \GwTopRatioWord, and the A~stars, which host bright debris discs, by about \YgAStarRatioWord, although only
\YgAStarNWord{} A~stars are in the sample. The M~dwarfs, the commonest stars in the volume, are under-represented, probably because
few of them have discs bright enough to attract an ALMA proposal. Planet hosts are about \WwHostRatioWord{} times over-represented.

Some of the most interesting nearby stars are too bright for a Gaia~DR3 parallax. For \RqBrightNWord{} of them the positions come
from the orbit of \citet{Akeson2021} for $\alpha$~Cen~A and B, from Hipparcos \citep{vanLeeuwen2007} for Vega and Fomalhaut, and
from the orbit of \citet{Bond2017} for Sirius~A, anchored on Gaia's position of Sirius~B. These stars have their own limits but
are not part of the statistical sample, the \PlNSysData{} systems that meet the rules above. Except for Vega, each belongs to a system already in the sample, $\alpha$~Cen through
Proxima Centauri, Sirius through Sirius~B and Fomalhaut through Fomalhaut~C (\JoFomCName; \citealt{Mamajek2013}). 
\section{What a transmitter would look like}\label{sec:method}

\begin{figure*}[t]
\centering
\includegraphics[width=\textwidth]{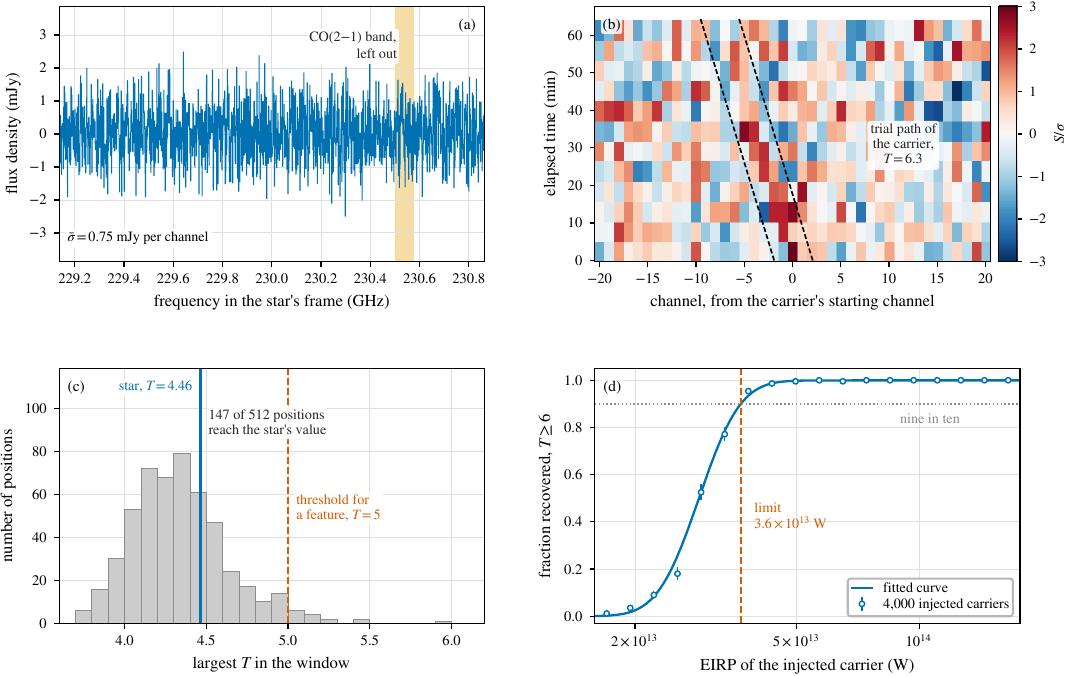}
\caption{\YhCapEpsWalk}
\label{fig:limit}
\end{figure*}

A carrier from a transmitter is much narrower than an ALMA channel, and it appears at the star but not on the blank sky around it
\citep{Sheikh2021}. It drifts slowly in frequency, because a transmitter on a rotating or orbiting body accelerates. At millimetre
wavelengths the drift grows with frequency, so a wide range of drift rates has to be tried, and the spectrum is crowded with
molecular lines that can mimic a carrier \citep{Mason2025}. We follow $\epsilon$~Eri through the
search, in the window that sets its limit, the deepest from fine channels in the survey (Fig.~\ref{fig:limit}), and use $\beta$~Pic to
show what gas looks like. Throughout, the search statistic $T$ is the signal-to-noise ratio of a narrow signal summed along a trial drift.

\keepheading\subsection{The spectrum at the star}\label{sec:calib}

To search a star we need its dynamic spectrum, the spectrum in every integration. We start from the calibrated visibilities delivered by
ALMA, the correlated signals of each pair of antennas, with the observatory's flags applied, and process them with \textsc{casa}
\citep{CASA2022}. We shift the centre of the field to the star's Gaia~DR3 position, carried forward for proper motion and parallax to the
time of the observation, and average the visibilities in every integration and channel. We then subtract the continuum, a running median
over blocks of channels, which leaves features a few channels wide untouched.

The position matters most for the nearest stars. Within \UyPosAudPc\,pc the spectrum is formed less than a tenth of a beam from the star,
except in two early observations of $\epsilon$~Eri and $\tau$~Cet that are a quarter to a third of a beam away. The coverage in
Section~\ref{sec:occ} allows for their lower response. Parallax was left out for some of the more distant stars, for which it is less
than 0.1\,arcsec.

$\epsilon$~Eri was observed on \YxEbDate{} in a mosaic of six overlapping pointings arranged around the star, each
\AeEpsOffLo--\AeEpsOffHi\,arcsec from it, so that the star lies at about a quarter of the peak response of each. We combine
the six pointings, weighting each by the square of its response at the star, and scale the result to the response of the nearest
one, \AeEpsA. Fig.~\ref{fig:limit}(a) shows the resulting spectrum, averaged over the \YhEpsSpanMin{}~min of the observation, with a
noise of \YhEpsSigma\,mJy per channel.

The same spectra are formed at \NCtrl{} blank-sky positions around the star, which play the part of the off-source position of a
single-dish observer. They lie several synthesised beams from the star, where a beam is the angular resolution of the array. The noise of
one channel in one integration, $\sigma(t,\nu)$, is the scatter of the blank-sky spectra, leaving out those within one beam of the
position being tested. The search itself runs on the frequencies observed at the telescope. To compare a feature with molecular lines, or
with other observations, we convert its frequency to the star's frame using the radial velocity from SIMBAD \citep{SIMBAD2000}. \ZgNNoRVWordCap{} stars
have no catalogued radial velocity, the Lupus star and the white dwarfs Wolf~219 and PM~J03433+1958. We place them at zero
barycentric velocity (Table~\ref{tab:nearline}).

Errors in the antenna phases weaken a point source. The fraction of its amplitude that survives, the coherence, enters every limit and is
usually measured on the phase calibrator \citep{Richards2022}. Towards $\epsilon$~Eri it is \YxEpsCoh. We return to its accuracy in
Section~\ref{sec:trust}.

\keepheading\subsection{Trial paths}\label{sec:drift}

Over a long observation the power of a drifting carrier is spread across many channels. Each integration's spectrum is therefore
shifted along a trial drift before the integrations are added. The search statistic at position $\mathbf{x}$ is
\begin{equation}
T(\mathbf{x},\nu)=\max_{\dot\nu}\;
\frac{\sum_{t} I\!\left(\mathbf{x},t,\nu+\dot\nu t\right)
       \big/\sigma^{2}(t,\nu+\dot\nu t)}
     {\left[\sum_{t}1\big/\sigma^{2}(t,\nu+\dot\nu t)\right]^{1/2}},
\end{equation}
where $I$ is the spectrum in integration $t$ at frequency $\nu$ and $\dot\nu$ is the trial drift rate. In words, $T$ is the
signal-to-noise ratio of the best straight path through the dynamic spectrum that starts at frequency $\nu$.

The drift range is set by an acceleration $a$, through $\dot\nu=\nu a/c$, so that it covers the same motions in every band. The
largest drift tried is about \KvGridCoef\,Hz\,s$^{-1}$ per GHz of the window's frequency. This corresponds to an acceleration of
about \GwGridAccelRound\,m\,s$^{-2}$, roughly that of a transmitter orbiting a solar-type star at a few hundredths of an au. The
range is the $\pm$\UgMasonOneGHz\,Hz\,s$^{-1}$ per GHz that \citet{Mason2025} used for ALMA, widened by a factor of
\UgGridMargin. It covers the orbital accelerations of all the known planets in the sample except TRAPPIST-1~b, which exceeds it for
about 29 per cent of its orbit. \citet{Sheikh2019} recommend a range about \UgSheikhFactor{} times wider
\citep[see also][]{Margot2021}, so transmitters with more extreme accelerations could escape us, as could those whose drift changes
appreciably during an observation. Successive trial drifts differ by half a channel over the length of the EB. In the $\epsilon$~Eri window the drifts reach
\YhEpsDmaxKHz\,kHz\,s$^{-1}$ either way, in \YhEpsNdrift{} steps in all, and Fig.~\ref{fig:limit}(b) shows one trial path, drawn by a
synthetic carrier added to the dynamic spectrum.

Adjacent start channels with $T\ge\StageNullTrig$ count as one \emph{feature}, placed at its largest value. Its slope is that of its
best trial path. Noise also has a best path, so the slope is not a measured drift.

\keepheading\subsection{Lines, noise and blank sky}\label{sec:gas}

\begin{figure}[tb]
\centering
\includegraphics[width=\columnwidth]{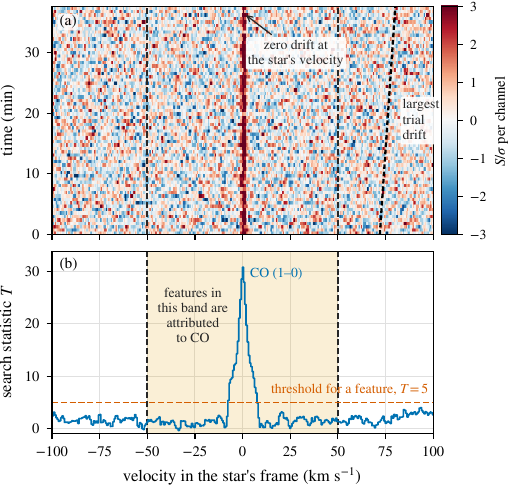}
\caption{CO(1--0) towards $\beta$~Pic in one observation, against velocity in the star's frame. (a)~The dynamic spectrum at the
star in units of its noise, each row averaging \UlLineFigIntPerRow{} integrations. The sloping dashed line marks the steepest drift
searched. (b)~The search statistic $T$. The shaded band, also marked by dashed lines in (a), is the $\pm$\MaskHalfKms\,km\,s$^{-1}$
within which a feature lies on the line.}
\label{fig:lines}
\end{figure}

A feature may be a molecular line, noise or something else. Gas gives itself away, because it emits at the frequencies of known lines
and hardly drifts, unlike a transmitter on a moving planet. Fig.~\ref{fig:lines}
shows this for the carbon monoxide (CO) of $\beta$~Pic. We compare each feature, in the star's frame, with lines of CO,
$^{13}$CO, C$^{18}$O, HCN, HCO$^+$, CS, CN, SiO, H$_2$CO, SO and [C\,\textsc{i}], and with \BtLineNRecombWord{} hydrogen
recombination lines. The transitions come from the Cologne Database for Molecular Spectroscopy \citep{CDMS2005},
queried through Splatalogue \citep{Splatalogue2007}. We take the \BtLineNTransMol{} transitions of these species with upper-level energies below \PnMaskEuMax\,K and Einstein coefficients within two orders of
magnitude of the strongest of their species.

A feature lies on a line if it falls within \MaskHalfKms\,km\,s$^{-1}$ of a listed transition, or within $\pm$\PnTellRadMHz\,MHz of
an atmospheric line of oxygen, water or ozone \citep{Pickett1998}. Such a feature is not counted, at the star or at any blank-sky
position, because gas can produce it. The line bands are also left out of the limits, and in a system's most sensitive window they
remove a median of \PnMaskMedPct\,per cent of the channels. In the $\epsilon$~Eri window this is the band around CO(2--1)
(Fig.~\ref{fig:limit}(a)). A window in which a line at the star reaches $T=\StageNullTrig$ even at zero drift is dominated by that
line. It takes no part in the comparison with blank sky, but it still sets limits outside the line bands.

Noise sometimes lines up along a sloping path and looks like a drifting carrier. To learn how often, we ran the same search on
\YhEpsNctrl{} positions of blank sky around each star. Towards $\epsilon$~Eri the strongest path at the star reaches
$T=\YhEpsStarT$, and \YhEpsNctrlGe{} of the blank-sky positions do at least as well (Fig.~\ref{fig:limit}(c)), so that peak is
unremarkable. The fraction of positions that reach a given $T$ is the chance that noise alone gives the star such a peak, and the sum of these fractions
over all windows is the number of false features to expect. For \ZkNoFreqWin{} of the \UkTabFineWin{} windows the frequencies of the
blank-sky peaks were not kept, and some of those peaks may lie on molecular lines, so we give the expected numbers as ranges. From the same
fractions, treating the windows as independent, we find the chance of at least the observed number of features. Neighbouring blank-sky
positions in the 7\,m fields share much of their noise, so for these chances we use, wherever possible, only positions at least two beams
apart.

\keepheading\subsection{How faint a carrier we could have found}\label{sec:sensitivity}

To turn a non-detection into a limit we need to know how faint a carrier the search would have found. Synthetic carriers are added
to the dynamic spectrum at the star and the unchanged search is run again, so that each window keeps its own noise and time
sampling. Several thousand carriers go into every window, \YhEpsNinj{} of them into the $\epsilon$~Eri window. A carrier counts as
recovered if a feature reaches $T=\QgCleanT$ within two channels of its starting channel. We set limits at $T=\QgCleanT$, just above
the strongest feature seen away from molecular lines, much as searches for gravitational waves set limits from their loudest event
\citep{Brady2004}. A narrow carrier leaves on average about
half its power in its strongest channel, or nearly three-quarters where the correlator averaged pairs of adjacent channels before delivery, and the injections
include this loss.

The limits refer to a carrier at the position of the star, present throughout the observation. Its starting frequency is drawn uniformly from the
unmasked channels and its drift uniformly from the trial range, and the recovery is averaged over both. Carriers whose track runs off
the window or across a line band stay in the count, so their losses are included. The limit of a window is the EIRP at which
nine carriers in ten are recovered, and the limit of a star is that of its most sensitive window. A window gives no limit when most of its blank-sky positions reach $T=\QgCleanT$ with no carrier added.

We also added carriers to the calibrated visibilities themselves, in a sample of windows. These need 3 to 17 per cent more power than
carriers added to the spectra, depending on the kind of window, and every limit includes this correction.

For a window at distance $d$ with channel width $\Delta\nu$ the limit is
\begin{equation}
\mathrm{UL}=\frac{m}{A\,C}\;E_{\rm trig},
\qquad E_{\rm trig}=4\pi d^{2}\,\PlTrigT\,\bar\sigma\,\Delta\nu ,
\label{eq:ul}
\end{equation}
where $\bar\sigma$ is the noise of one channel averaged over the EB and $E_{\rm trig}$ is the EIRP of a steady carrier that would just
reach $T=\PlTrigT$ if all of it fell in one channel. $A$ is the primary-beam response at the star and $C$ the coherence. The multiple $m$,
measured by the injections, says how many times more power a real carrier needs to be recovered nine times in ten at $T=\QgCleanT$. It is typically
\ZoConvFive, and 2.1 for $\epsilon$~Eri, where the correlator averaged pairs of channels. For $\epsilon$~Eri the result is
$\JlULEpsEri$\,W, the nine-in-ten point of Fig.~\ref{fig:limit}(d). The inputs for every system are in the public data tables.

\keepheading\subsection{Testing the strongest features}\label{sec:return}

A transmitter on an orbiting planet should be seen again. We test this for every feature with $T\ge\RqThrH$ that lies away from the
molecular lines and whose star was observed again. For each we simulate \BvOrbN{} transmitters on circular orbits, seen from random
directions and at random phases, whose acceleration matches the slope of the feature and whose path stays straight during the discovery
observation. The orbits range from a period of half a day to about the widest that can give the slope. Because noise also has a slope
(Section~\ref{sec:drift}), this tests a population of possible carriers and not one measured orbit.

Each simulated carrier has the measured strength of the feature, to within \ZsTFiveFivePct{} per cent. We follow it to the dates of the
star's other observations, add it to those spectra and run the same search over every frequency that the orbits reach. It is found again
if it gives the strongest value there and passes a repeat threshold, the value that noise exceeds in those observations only
\BvOrbFalseWord. A real signal that noise had helped into our list would be weaker than it looks, so these simulations tell us how
often a carrier as strong as the measured peak would have been seen again, and are optimistic for a fainter one.

The strongest features are also tested against the instrument and against interference. A source in the sky is seen by every antenna, so we
split the signal by antenna and fit a point source to it. Interference would affect every star observed at the same frequency, so we compare
the features with one another, with atmospheric lines and with the image sideband, the mirror-image band from which a receiver can also pick
up signals. An artefact of the correlator or the calibration would be strongest at the pointing centre of the field, where most stars lie but
no blank-sky position does, so we run the same search at the pointing centres of the fields without a nearby star.

\keepheading\subsection{Coarse channels: a search for a steady excess}\label{sec:coarse}

The channels of the coarse windows are too wide to follow a drifting carrier. In \YfDriftLtOnePct\,per cent of them even the fastest drift we
search moves a carrier by less than one channel over a whole observation. These windows therefore give a search for a steady excess in one
channel, and a peak found there would need confirming at higher resolution before it could be called a carrier. Carriers are injected with the
same spread of drifts as in the fine-channel windows. Every coarse window is searched in this way, including those of the fine-channel
systems, where the coarse limits are typically \YwCoarseRatioWord{} times weaker than the fine ones. They change no limit in
Table~\ref{tab:persys}, but they add much to the coverage.
\section{Signals at the stars}\label{sec:results}

ALMA recorded no signal that we can attribute to a transmitter. The bright features are carbon monoxide. Most of the fainter ones are what
noise would produce, and none of the strongest returned where we had another observation at the same frequency.

\keepheading\subsection{Carbon monoxide}\label{sec:co}

\begin{table*}[t]
\centering
\caption{Features on CO lines, one row per star. $N$ is the number of observations whose strongest feature in the CO band is listed.
$\Delta v$ is the velocity of the strongest feature relative to the star's systemic velocity (for TWA~3A the centre of its disc)
and $v_{\rm LSR}$ its velocity relative to the local
standard of rest, both in the radio convention (velocity proportional to frequency offset). Slope is that of its best trial path and $T_0$ is $T$ at zero drift in the same starting channel.
$^{a}$\,Gaia DR3 6015967739554000768, placed at zero barycentric velocity because no radial velocity is known. The cloud
line then lies about \ZgLupCloudOff\,km\,s$^{-1}$ from the centre of its band. $^{b}$\,In one of the four observations the strongest feature in the CO band is a
weak one about \PkLupusFeatOffset\,km\,s$^{-1}$ from the cloud line.}
\label{tab:nearline}
\footnotesize
\setlength{\tabcolsep}{3.5pt}
\begin{tabular}{@{}llrrrrrrl@{}}
\hline
Star & Line & $N$ & $\Delta v$ & $v_{\rm LSR}$ & $T$ & Slope & $T_0$ & Origin \\
 & & & (km\,s$^{-1}$) & (km\,s$^{-1}$) & & (Hz\,s$^{-1}$) & & \\
\hline
$\beta$~Pic & CO(1--0), CO(2--1) & 11 & +0.1 & +1.5 & 35.6 & $-$266 & 35.2 & disc of the star \\
HD 48370 & CO(2--1) & 1 & +17.8 & +23.9 & 26.4 & $-$9 & 26.4 & Galactic cloud behind the star \\
Lupus star$^{a}$ & CO(2--1) & 4 & -- & +3.8 & 9.4 & $-$27 & 9.4 & Lupus cloud behind the star$^{b}$ \\
HD 139084 & CO(3--2) & 1 & $-$23.7 & $-$20.8 & 6.7 & $-$95 & 6.7 & Galactic cloud behind the star \\
TWA 3A & CO(2--1) & 2 & \YvTwaDv & $-$1.3 & 6.3 & +492 & 2.5 & on the line of the disc \\
HD 285968 & CO(2--1) & 3 & $-$8.7 & +5.4 & 6.1 & $-$50 & 6.1 & Taurus cloud behind the star \\
\hline
\end{tabular}
\space%
\end{table*}

\begin{figure*}[t]
\centering
\includegraphics[width=\textwidth]{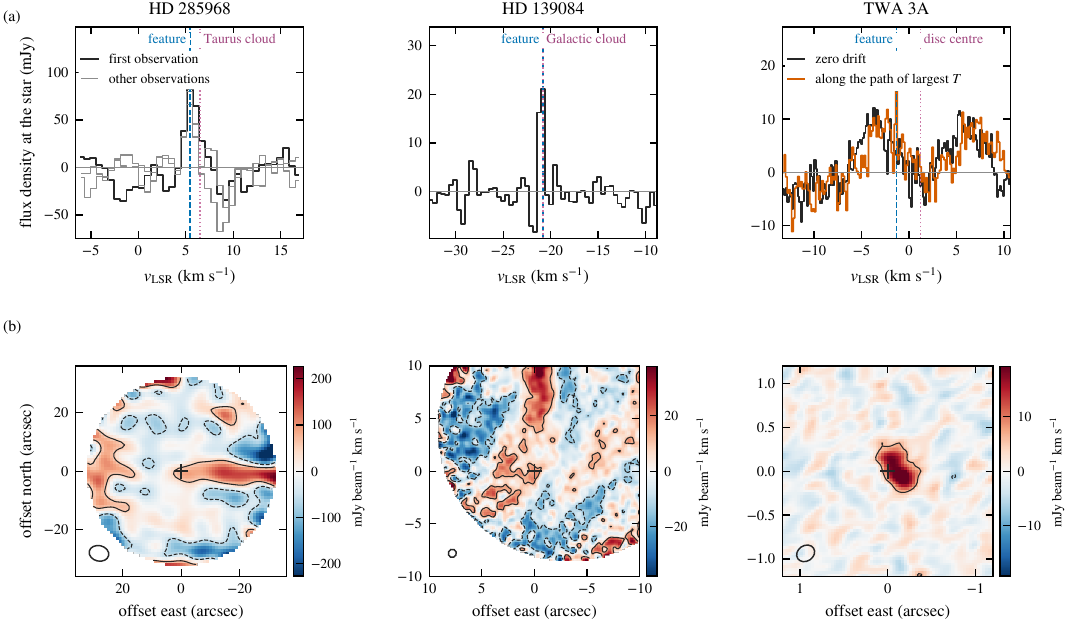}
\caption{Three of the CO features of Table~\ref{tab:nearline}: HD~285968, HD~139084 and TWA~3A. (a)~Spectrum at the star, averaged
over each observation at zero drift, and for TWA~3A also summed along the feature's best trial path. Dashed lines mark the feature,
and dotted lines the velocity of CO in the Taurus cloud and the Galactic plane \citep{Dame2001} or of the centre of the TWA~3A disc
\citep{Czekala2021}. Velocities are relative to the kinematic local standard of rest (radio convention), with channels of
\WvFigEightDvA, \WvFigEightDvB{} and \WvFigEightDvC\,km\,s$^{-1}$ from left to right. (b)~CO emission in the ALMA archive images,
integrated over the velocities of the feature, with the star (cross), the beam (ellipse) and contours at $\pm3\sigma$. The images
are corrected for the primary beam, and $\sigma$ is the noise inside the half-power circle in line-free channels.
\citet{CroninColtsmann2023} studied the HD~139084 field at the velocity of its companion, well away from this line.}
\label{fig:cofeat}
\end{figure*}

Every bright feature is carbon monoxide in the beam towards the star, from the disc of $\beta$~Pic or from an interstellar cloud
far behind the star (Table~\ref{tab:nearline}). The feature towards TWA~3A also lies on a CO line and is discussed in
Section~\ref{sec:twa}. Most of these lines reach the threshold for a feature even at zero drift.
The circumstellar CO of $\beta$~Pic \citep{Dent2014,Matra2017} appears in every EB that covers it. It is strong in the 7\,m data
and weak in the deeper 12\,m data, where the disc is resolved and little of its emission falls on the star.

The interstellar lines give themselves away in two ways. Their velocities match those of CO in the Galactic survey of
\citet{Dame2001}, and the archive images show the emission spreading well beyond the star (Fig.~\ref{fig:cofeat}). Towards
HD~285968 the line comes from the Taurus clouds and returns at the same velocity in all three
observations. Towards HD~139084, near the Galactic plane, the image shows positive and negative structure across the field, as an
interferometer gives when it filters out smooth, extended emission. On a ring of positions just over a beam from the star,
\UvHdOneThreeNineRingHit{} of \UvHdOneThreeNineRingN{} reach the threshold for a feature, far more than a point source at the star
would give. Towards HD~48370 the emission fills the field, and towards the Lupus star the line of the Lupus clouds returns in
\BtLupusNObs{} of its four observations.
Two weaker features in the CO band, towards HIP~10679 and HR~1010, are strongest far from zero drift and are as weak as noise
features.

Other molecules add almost nothing. \UkNoncoNWordCap{} further features lie in the bands we mask around lines of SO and SiO, and none
in those of recombination or atmospheric lines. None of the three shows its line in the time-averaged spectrum, and blank sky gives
as many in these bands. We come back to the strongest of the three, towards \UkNoncoLoboMaxStar{}, in Section~\ref{sec:weak}.

\keepheading\subsection{Faint features}\label{sec:weak}

\begin{table}[tb]
\centering
\caption{Windows at the stars and in the fields without a nearby star whose strongest feature away from every listed line reaches
$T\ge\StageNullTrig$ or $T\ge\RqThrH$, and the numbers expected from blank sky. Where the frequency of a blank-sky peak is not known,
the range runs from assuming that all such peaks lie on lines to assuming that none does. $^{a}$\,Fine-channel windows of the
\JlTabFurEB{} further observations in Table~\ref{tab:datasets}. The ranges span two ways of counting the same blank-sky positions. $^{b}$\,Excluding one Vega window at \BbVtwoNu\,GHz, where a step between sections of the
window, left by the correlator, raises the blank sky as much as the star.}
\label{tab:counts}
\footnotesize
\setlength{\tabcolsep}{2pt}
\begin{tabular}{@{}lrrrrr@{}}
\hline
 & Windows & \multicolumn{2}{c}{$T\ge\StageNullTrig$} & \multicolumn{2}{c}{$T\ge\RqThrH$} \\
 & & found & expected & found & expected \\
\hline
Stars, fine & \UkTabFineWin & \UkTabFineFiveObs & \UkTabFineFiveExpLo--\UkTabFineFiveExpHi & \UkTabFineHalfObs & \UkTabFineHalfExpLo--\UkTabFineHalfExpHi \\
Stars, other obs.$^{a}$ & \WvOwStarWin & 11 & 10--15 & 0 & 1--2 \\
Stars, coarse & \BlCoarseWinTabOne & \UkTabCoarseFiveObs & \UkTabCoarseFiveExpLo--\UkTabCoarseFiveExpHi & \UkTabCoarseHalfObs & \UkTabCoarseHalfExpLo \\
Bright stars$^{b}$ & \UkTabBrightWin & \UkTabBrightFiveObs & \UkTabBrightFiveExpLo--\UkTabBrightFiveExpHi & \UkTabBrightHalfObs & \UkTabBrightHalfExpLo--\UkTabBrightHalfExpHi \\
No nearby star & \UkTabFreeWin & \UkTabFreeFiveObs & \UkTabFreeFiveExpLo & \UkTabFreeHalfObs & \UkTabFreeHalfExpLo \\
\hline
\end{tabular}

\space%
\end{table}

Are there more faint features at the stars than on the blank sky beside them? At $T\ge\StageNullTrig$ there are not. We leave out
\UkFineLineWinWord{} of the \UkFineAllWin{} fine-channel windows, which are dominated by a molecular line. Of the other \UkTabFineWin,
\UkTabFineFiveObs{} contain a feature away from the listed lines, where blank sky predicts between 27 and 35 (Table~\ref{tab:counts}). The
coarse windows hold no feature, the fields without a nearby star are consistent with blank sky, and no feature away from the lines reaches
$T=\QgCleanT$ at any star.

At $T\ge\RqThrH$ there are slightly more than expected. Six windows reach this level where blank sky predicts about three, and noise alone
would give six or more in \UkThinMainPctLo--\UkThinMainPctHi\,per cent of surveys like ours. One further feature is a matter of judgement.
Towards \UkNoncoLoboMaxStar{} a peak of $T=5.52$ lies 48\,km\,s$^{-1}$ from a line of sulphur monoxide (SO), just inside the band that we
leave out, and we added SO to the list of lines after seeing the spectra. If it is counted there are seven, which noise would give in about
2--7\,per cent of surveys. It did not return in \UkHdSixRepObsWord{} reobservations. Vega, outside the statistical sample, adds one
more feature.

An excess this small could be chance, particularly as we also chose the level $T=\RqThrH$ after seeing the spectra. The other observations of
the same stars show no sign of it, with no such feature in \WvOwStarWin{} fine-channel windows where one or two are expected. The better test is
whether the features themselves return.

\keepheading\subsection{Do the strongest features return?}\label{sec:peaks}

\begin{figure*}[t]
\centering
\includegraphics[width=\textwidth]{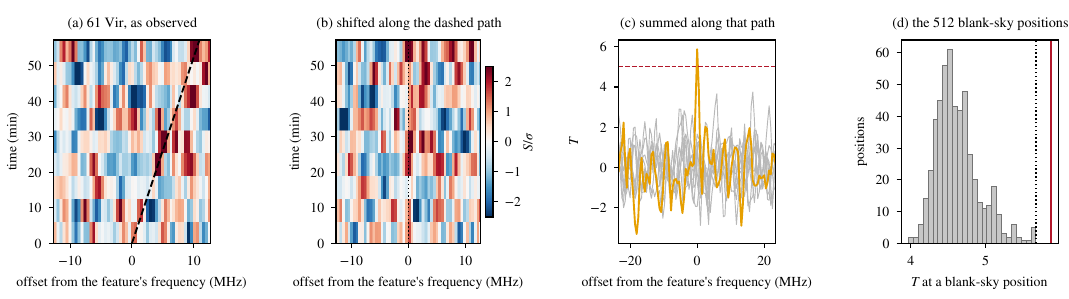}
\caption{The strongest feature, towards 61~Vir on \EvADate. (a)~The dynamic spectrum at the star against the offset from the
feature's frequency, with the trial path of largest $T$ dashed (\EvADrift\,Hz\,s$^{-1}$, observatory frame). (b)~The same rows
shifted along that path. For display each row averages \UlEvIntPerRow{} integrations of \UlEvTint\,s. (c)~The statistic $T$ along
that path, at the star (orange) and at blank-sky positions (grey), with the threshold for a feature dashed. (d)~$T$ at the \NCtrl{}
blank-sky positions, with the value at the star (solid) and the largest blank-sky value (dotted).}
\label{fig:event}
\end{figure*}

\begin{table}[tb]
\centering
\caption{The strongest features and the search for their return. $M_\star$ is the stellar mass, $\nu_\star$ the frequency in the star's
frame, and Slope that of the best trial path, in the observatory frame. The last four columns are explained in
Section~\ref{sec:peaks}. For the 7\,m array the thresholds use only blank-sky positions at least two beams apart. $^{a}$\,Outside the statistical sample.}
\label{tab:peaks}
\scriptsize
\setlength{\tabcolsep}{1.3pt}
\begin{tabular}{@{}lrrrrrrrr@{}}
\hline
Star & $M_\star$ & $\nu_\star$ & $T$ & Slope & Other & Largest & Thres- & Found \\
 & (M$_\odot$) & (GHz) & & (Hz\,s$^{-1}$) & obs. & $T$ & hold & again \\
\hline
61 Vir & 0.94 & 346.3232 & 5.88 & +3182 & 6 & 4.68 & 5.64 & 383 \\
HD 61005 & -- & 871.0920 & 5.73 & +2390 & 0 & -- & -- & -- \\
HD 23484 & 0.79 & 230.8006 & 5.69 & $-$1422 & 1 & 4.25 & 4.58 & 210 \\
HD 14055 & 2.33 & 331.7664 & 5.69 & $-$3857 & 28 & 5.35 & 5.86 & 400 \\
HD 172555 & 1.77 & 341.5536 & 5.65 & $-$2902 & 2 & 4.69 & 5.37 & 298 \\
HD 10647 & 1.10 & 344.5205 & 5.54 & +2598 & 9 & 4.99 & 5.43 & 345 \\
\hline
Vega$^{a}$ & 2.15 & 230.7027 & 5.67 & $-$2496 & 11 & 4.78 & 5.30 & 385 \\
\hline
\end{tabular}
\space%
\end{table}

None of the strongest features returned. Table~\ref{tab:peaks} lists the six strongest of the statistical sample and the one towards Vega, and
Fig.~\ref{fig:event} shows the strongest, towards 61~Vir. For each star the table gives the number of other observations that cover the
frequency of the feature, the largest $T$ found in them, the threshold it would have had to pass, and how many of the \BvOrbN{} simulated
carriers of Section~\ref{sec:return} would have passed it. Carriers that drift out of the observed frequencies count as not found.

Five of the six stars were observed again at the frequency of their feature. At \UyFourOfFiveWord{} of them a carrier as strong as the measured
peak would have been found again in about three-quarters or more of the simulations. At HD~23484, observed again only once, the chance was about
even (\YvRepHdbN{} of \BvOrbN). HD~61005 has not been observed again at the frequency of its feature. Vega's feature did not return in
\YvRepVegaNobs{} further observations within about five weeks, which would have found such a carrier in \YvRepVegaN{} of \BvOrbN{} simulations.
The slope towards HD~14055 is at the edge of the range we search, so a real carrier there could be drifting faster than we have tested.

Nothing in the data ties these features to gas or to the instrument. None is carried by a single antenna or shares its sky
frequency with another feature, an atmospheric line or an image-sideband frequency. No two of the seven share a receiver baseband
frequency.

\keepheading\subsection{The feature towards TWA~3A}\label{sec:twa}

One feature deserves a closer look. The strongest feature towards TWA~3A lies on the CO(2--1) line of the star's resolved disc
\citep{Czekala2021}, at \YvTwaDv\,km\,s$^{-1}$ from the disc centre (Table~\ref{tab:nearline}). What sets it apart is its slope. It reaches
$T=\UtThrT$ along its best trial path, but only $T_0=\UtThrTzero$ in the same channel at zero drift, although the disc line itself is plain in
neighbouring channels (Fig.~\ref{fig:cofeat}(a)). Nothing points to the instrument. The signal is spread over all \UtAntNant{} antennas, as a
source in the sky would be, and no other feature, atmospheric line or image frequency accounts for it. It peaks \UtAntOffBeams~$\pm$~\UtAntErrBeams{}
beams \UtAntDir{} of the star, on the side of the disc that is bright in CO.

Could noise on the disc's own line look like this? We simulated the line as a rotating disc \citep{Czekala2021}, as a smooth source and as the
observed profile, added fresh noise to each and ran the same search. A peak at least as strong appears somewhere in the CO band in \UtNullCPct{}
to \UtNullRPct{} per cent of the simulations, depending on the model. Peaks that also share the feature's channel, or its steep slope and weakness
at zero drift, are much rarer, at most 2 in \ZrTwaRotN{} and about 4 per cent respectively. We knew to look for those properties only because the
feature has them, however, so the chance over the whole band is the fair comparison.

TWA~3A was also observed \BvTwaSecDays{} days earlier. That observation shows nothing along the path of the feature, although a carrier on an
orbit could have moved to another frequency between the two dates. The strongest feature in its CO band again lies on the disc line, with
$T=5.5$ and a different slope. We conclude that the feature cannot be told apart from the emission of the disc. It is stronger than the
level $T=\QgCleanT$ at which we set limits, but the CO band takes no part in them. A deeper observation would settle the matter
(Section~\ref{sec:next}).
\keepheading\section{Limits on transmitter power}\label{sec:limits}

What would it take to be seen? Two transmitters give a sense of scale. The Arecibo planetary radar reached about $\YgAreciboEirp$\,W at
\YgAreciboGHz\,GHz, a centimetre wavelength far from the ALMA bands \citep{EarthDetectingEarth2025}. A \BenchDiam\,m dish with an
aperture efficiency of \JoBenchEta, radiating a megawatt at \BenchFreqGHz\,GHz, would have an EIRP of $\JlBenchEirp$\,W, about 30 times more.

\begin{table}[t]
\centering
\caption{Limits towards the nearest and best-known systems, from Tables~\ref{tab:persys} and~\ref{tab:coarse}. Ratio is the limit
divided by the EIRP of the Arecibo planetary radar. Vega is outside the statistical sample.}
\label{tab:nearby}
\footnotesize
\setlength{\tabcolsep}{2.5pt}
\begin{tabular}{@{}lrcrrrr@{}}
\hline
Star & $d$ & Band & $\nu$ & $\Delta\nu$ & UL & Ratio \\
 & (pc) & & (GHz) & & ($10^{13}$\,W) & \\
\hline
$\alpha$~Cen~A & 1.33 & 3 & 90 & 15.6 MHz & 1.2 & 0.62 \\
$\alpha$~Cen~B & 1.33 & 3 & 90 & 15.6 MHz & 1.3 & 0.66 \\
Proxima Cen & 1.30 & 6 & 226 & 15.6 MHz & 6.8 & 3.4 \\
G~272-61~A & 2.72 & 3 & 92 & 15.6 MHz & 6.0 & 3.0 \\
Barnard's Star & 1.83 & 6 & 224 & 15.6 MHz & 22 & 11 \\
Wolf~359 & 2.41 & 6 & 224 & 15.6 MHz & 26 & 13 \\
$\epsilon$~Eri & 3.2 & 6 & 230 & 977 kHz & 3.6 & 1.8 \\
$\tau$~Cet & 3.7 & 6 & 231 & 488 kHz & 9.5 & 4.8 \\
Luyten's Star & 3.8 & 6 & 226 & 15.6 MHz & 64 & 32 \\
TRAPPIST-1 & 12.5 & 7 & 347 & 488 kHz & 20 & 10 \\
Vega & 7.7 & 6 & 231 & 488 kHz & 99 & 50 \\
\hline
\end{tabular}
\space%
\end{table}

\keepheading\subsection{The nearest stars}\label{sec:nearest}

Of the \UyNWithinFive{} stars within five parsecs that have limits, only $\alpha$~Cen~A and B lie below the EIRP of the Arecibo radar,
and $\epsilon$~Eri comes within a factor of two (Table~\ref{tab:nearby}).

The nearest Sun-like stars give the most striking result. For $\alpha$~Cen the limits are $\ZsAcenAUl$\,W towards A and $\ZsAcenBUl$\,W towards
B, from a Band~3 window near 90\,GHz. They come from coarse channels, so a transmitter at this power would have shown up as a steady excess in one
channel, a candidate that would still have needed confirming at higher resolution. Drift matters little here, since even the fastest we
consider moves the carrier by less than a fifth of a channel.

Towards $\epsilon$~Eri the limit is $\JlULEpsEri$\,W. The star lies far out in every
pointing of the mosaic, so errors in the pointing (0.6\,arcsec; \citealt{ALMAHandbook}) and in the width of the beam (taken as 5 per cent)
leave the limit uncertain by about \YxEpsBeamPct\,per cent. A transmitter at the planet $\epsilon$~Eri~b would need more power. On the date of
the observation the orbit of \citet{Thompson2025} places it \YxEbSep\,arcsec north-west of the star, where the search keeps \YxEbResp{} of its
response, so it would need about $10^{14}$\,W.

The other nearby systems need more. Proxima Centauri and the two stars of G~272-61 would need \UyProxWord{} times the Arecibo EIRP,
and Barnard's Star and Wolf~359 \UyBarnWolfWord{} times (Table~\ref{tab:nearby}).

\keepheading\subsection{The typical star}\label{sec:typical}

\begin{figure}[t]
\centering
\includegraphics[width=\columnwidth]{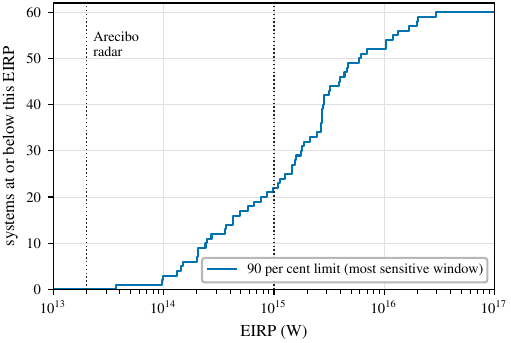}
\caption{Number of systems with a 90 per cent limit at or below a given EIRP, in the fine-channel sample (\PlNSysLim{} systems).
Dotted lines mark the Arecibo planetary radar and $10^{15}$\,W.}
\label{fig:limits}
\end{figure}

\begin{table*}[t]
\centering
\caption{Limits of the fine-channel systems, in order of limit (UL). $d$ is the distance, and $\nu$ and $\Delta\nu$ the centre frequency and
channel width of the most sensitive window. Width is the total width searched in fine channels. The next columns describe a $10^{15}$\,W carrier. Band~6 is the effective
width in Band~6 (Section~\ref{sec:occ}) and $q$ the mean chance of recovery over all the frequencies searched, first for the fine-channel
windows and then for all windows, coarse included. Each counts only the most sensitive observation at a given frequency. $^{a}$\,Outside the statistical sample. $^{\dagger}$\,Known planet in the optimistic habitable zone \citep{Kopparapu2014}.
$^{\ddagger}$\,In the zone from which the Earth is seen to transit the Sun. $^{\ast}$\,Observed with the 7\,m array, the others with
the 12\,m array. $^{\flat}$\,Coherence below \AwLowCohCut, so that the limit is individually uncertain.}
\label{tab:persys}
\scriptsize

\setlength{\tabcolsep}{2.0pt}
\begin{tabular}{@{}lrrrrrrrrr@{}}
\hline
System & $d$ & $\nu$ & $\Delta\nu$ & UL & Width & \multicolumn{2}{c}{Fine windows} & \multicolumn{2}{c}{All windows} \\
 & & & & & & Band~6 & $q$ & Band~6 & $q$ \\
 & (pc) & (GHz) & (kHz) & ($10^{14}$\,W) & (GHz) & (GHz) &  & (GHz) &  \\
\hline
$\epsilon$~Eri & 3.2 & 229.97 & 977 & 0.36 & 2.28 & 2.28 & 1.00 & 10.10 & 0.91 \\
$\tau$~Cet$^{\ast}$ & 3.7 & 230.55 & 488 & 0.95 & 1.76 & 1.76 & 1.00 & 13.26 & 1.00 \\
LP 876-10 (Fomalhaut C) & 7.7 & 345.83 & 488 & 0.97 & 1.40 & 0.00 & 1.00 & 0.00 & 1.00 \\
HD 69830$^{\dagger}$ & 12.6 & 335.38 & 244 & 1.3 & 3.32 & 3.00 & 1.00 & 5.87 & 0.84 \\
61 Vir & 8.5 & 345.79 & 488 & 1.4 & 1.52 & 0.00 & 0.94 & 0.00 & 0.81 \\
AU Mic & 9.7 & 230.56 & 488 & 1.5 & 3.34 & 1.65 & 1.00 & 6.65 & 0.68 \\
AT Mic AB & 9.8 & 346.04 & 488 & 2.0 & 1.40 & 0.00 & 1.00 & 0.00 & 0.74 \\
TRAPPIST-1$^{\dagger}$ & 12.5 & 346.59 & 488 & 2.0 & 1.31 & 0.00 & 1.00 & 0.00 & 0.55 \\
$\beta$~Pic & 19.6 & 241.77 & 122 & 2.0 & 3.79 & 2.88 & 0.98 & 2.88 & 0.31 \\
HD 207129 & 15.6 & 230.57 & 488 & 2.4 & 1.76 & 1.67 & 0.95 & 2.64 & 0.39 \\
GJ 3379$^{\ast}$ & 5.2 & 229.96 & 488 & 2.4 & 1.81 & 1.81 & 1.00 & 3.97 & 0.56 \\
HD 38858 & 15.2 & 230.50 & 488 & 2.7 & 1.78 & 1.65 & 0.93 & 3.79 & 0.56 \\
GJ 14 & 14.7 & 227.22 & 488 & 3.6 & 3.00 & 3.00 & 1.00 & 3.00 & 0.47 \\
HD 139664 & 17.4 & 230.55 & 488 & 3.6 & 1.65 & 1.65 & 1.00 & 1.69 & 0.26 \\
HN Lib$^{\ast}$$^{\dagger}$ & 6.3 & 229.99 & 488 & 4.2 & 1.76 & 1.76 & 1.00 & 1.77 & 0.25 \\
HD 53143 & 18.3 & 230.53 & 977 & 4.2 & 1.76 & 1.67 & 0.95 & 1.72 & 0.16 \\
HD 10647$^{\dagger}$ & 17.3 & 345.79 & 488 & 4.8 & 5.50 & 1.65 & 0.96 & 1.65 & 0.32 \\
HD 202628 & 23.8 & 230.51 & 488 & 5.7 & 1.79 & 1.65 & 0.92 & 1.65 & 0.23 \\
TWA 3A & 37.1 & 230.54 & 122 & 6.6 & 0.28 & 0.28 & 1.00 & 0.28 & 0.08 \\
GJ 849$^{\ast}$ & 8.8 & 230.02 & 488 & 7.5 & 1.76 & 1.76 & 1.00 & 1.76 & 0.25 \\
HD 92945 & 21.5 & 345.00 & 977 & 8.6 & 3.24 & 0.00 & 0.91 & 0.00 & 0.45 \\
HD 285968$^{\ast}$ & 9.5 & 229.97 & 488 & 9.8 & 1.80 & 1.65 & 0.92 & 1.65 & 0.23 \\
HD 161868 & 29.7 & 227.22 & 488 & 11 & 6.45 & 2.36 & 0.37 & 2.36 & 0.18 \\
$\eta$~Crv & 18.2 & 343.34 & 488 & 11 & 6.36 & 0.00 & 0.39 & 0.00 & 0.15 \\
TX PsA & 20.8 & 346.03 & 488 & 12 & 1.40 & 0.00 & 0.51 & 0.00 & 0.11 \\
HIP 490 & 38.8 & 230.53 & 244 & 14 & 0.79 & 0.18 & 0.23 & 0.18 & 0.03 \\
HR 1010$^{\ast}$ & 12.0 & 230.53 & 977 & 15 & 2.48 & 0.53 & 0.21 & 0.53 & 0.04 \\
HD 110411 & 38.9 & 219.58 & 244 & 15 & 4.34 & 0.13 & 0.03 & 0.13 & 0.01 \\
HD 107146 & 27.5 & 355.14 & 488 & 15 & 3.24 & 0.00 & 0.10 & 0.00 & 0.02 \\
LP 476-207 & 23.8 & 346.02 & 488 & 17 & 1.40 & 0.00 & 0.07 & 0.00 & 0.01 \\
$\kappa$~CrB & 30.0 & 230.57 & 977 & 17 & 1.68 & 0.24 & 0.14 & 0.24 & 0.03 \\
\hline
\end{tabular}
\space%
\end{table*}

\begin{table*}[t]
\centering
\scriptsize
\textbf{Table~\ref{tab:persys}} (continued).\par\smallskip
{\renewcommand{\arraystretch}{0.97}%

\setlength{\tabcolsep}{2.0pt}
\begin{tabular}{@{}lrrrrrrrrr@{}}
\hline
System & $d$ & $\nu$ & $\Delta\nu$ & UL & Width & \multicolumn{2}{c}{Fine windows} & \multicolumn{2}{c}{All windows} \\
 & & & & & & Band~6 & $q$ & Band~6 & $q$ \\
 & (pc) & (GHz) & (kHz) & ($10^{14}$\,W) & (GHz) & (GHz) &  & (GHz) &  \\
\hline
HD 170773 & 36.9 & 227.24 & 488 & 18 & 6.52 & 0.07 & 0.01 & 0.07 & 0.00 \\
LP 736-15 & 21.2 & 345.82 & 977 & 21 & 1.40 & 0.00 & 0.01 & 0.00 & 0.00 \\
51 Eri & 29.9 & 230.53 & 1953 & 24 & 1.65 & 0.00 & 0.00 & 0.00 & 0.00 \\
HD 14055 & 35.7 & 227.22 & 488 & 26 & 6.28 & 0.00 & 0.00 & 0.00 & 0.00 \\
LHS 1140$^{\ast}$$^{\dagger}$ & 15.0 & 230.00 & 488 & 26 & 1.78 & 0.00 & 0.00 & 0.00 & 0.00 \\
GJ 2006A & 35.0 & 346.02 & 488 & 27 & 1.40 & 0.00 & 0.00 & 0.00 & 0.00 \\
HD 23484$^{\ast}$ & 16.2 & 230.53 & 977 & 27 & 1.77 & 0.00 & 0.00 & 0.00 & 0.00 \\
HD 61005 & 36.5 & 230.52 & 244 & 27 & 18.18 & 0.00 & 0.00 & 0.00 & 0.00 \\
L 836-122 & 28.7 & 346.00 & 488 & 28 & 1.40 & 0.00 & 0.00 & 0.00 & 0.00 \\
HD 155555C & 30.4 & 346.01 & 488 & 28 & 1.40 & 0.00 & 0.00 & 0.00 & 0.00 \\
CP$-$72 2713 & 36.7 & 345.12 & 488 & 28 & 5.22 & 0.00 & 0.00 & 0.00 & 0.00 \\
HD 172555$^{\flat}$ & 28.8 & 340.94 & 488 & 31 & 4.64 & 0.00 & 0.00 & 0.00 & 0.00 \\
CD$-$57 1054 & 26.9 & 345.99 & 488 & 32 & 1.40 & 0.00 & 0.00 & 0.00 & 0.00 \\
TYC 2211-1309-1 & 35.4 & 346.00 & 488 & 38 & 1.40 & 0.00 & 0.00 & 0.00 & 0.00 \\
Barta 161 12 & 37.3 & 346.02 & 488 & 39 & 1.40 & 0.00 & 0.00 & 0.00 & 0.00 \\
UCAC3 176-23654 & 34.3 & 346.02 & 488 & 43 & 1.40 & 0.00 & 0.00 & 0.00 & 0.00 \\
TWA 7$^{\flat}$ & 34.1 & 345.99 & 244 & 46 & 0.66 & 0.00 & 0.00 & 0.00 & 0.00 \\
Wolf 219 & 18.9 & 230.13 & 488 & 47 & 1.65 & 0.00 & 0.00 & 0.00 & 0.00 \\
PM J03433+1958$^{\ddagger}$ & 20.8 & 230.13 & 488 & 58 & 1.65 & 0.00 & 0.00 & 0.00 & 0.00 \\
HD 139084 & 38.7 & 346.01 & 488 & 61 & 1.40 & 0.00 & 0.00 & 0.00 & 0.00 \\
HD 45184$^{\ast}$ & 21.9 & 230.53 & 977 & 69 & 1.66 & 0.00 & 0.00 & 0.00 & 0.00 \\
WD 0407+179 & 34.1 & 230.13 & 488 & 100 & 1.65 & 0.00 & 0.00 & 0.00 & 0.00 \\
HD 31392$^{\ast}$ & 25.8 & 230.52 & 977 & 104 & 1.65 & 0.00 & 0.00 & 0.00 & 0.00 \\
UCAC2 20312880$^{\flat}$ & 33.8 & 345.96 & 488 & 120 & 1.40 & 0.00 & 0.00 & 0.00 & 0.00 \\
Lupus star & 35.0 & 345.98 & 488 & 130 & 12.36 & 0.00 & 0.00 & 0.00 & 0.00 \\
LP 353-51$^{\flat}$ & 27.1 & 346.02 & 488 & 160 & 1.40 & 0.00 & 0.00 & 0.00 & 0.00 \\
HD 48370$^{\ast}$ & 36.0 & 219.48 & 488 & 200 & 2.18 & 0.00 & 0.00 & 0.00 & 0.00 \\
HD 89452$^{\ast}$ & 36.2 & 230.53 & 977 & 200 & 1.65 & 0.00 & 0.00 & 0.00 & 0.00 \\
HD 377$^{\ast}$ & 38.4 & 230.54 & 977 & 290 & 1.65 & 0.00 & 0.00 & 0.00 & 0.00 \\
\hline
\rule{0pt}{2.3ex}Vega$^{a}$ & 7.7 & 230.55 & 488 & 9.9 & -- & -- & -- & -- & -- \\
\hline
\end{tabular}
}
\end{table*}

\begin{table*}[t]
\centering
\caption{Limits from coarse windows, for every system without a fine-channel limit and for the bright stars other than Vega. The
columns are as in Table~\ref{tab:persys}, with width, Band~6 and $q$ for the coarse windows, and the window that sets each limit has \PlAcSixChanMHz\,MHz
channels. $^{\dagger}$\,Known planet in the optimistic habitable zone \citep{Kopparapu2014}. $^{\ddagger}$\,In the zone from which the Earth is seen to transit the Sun. The distance of Sirius~A is from its
Hipparcos parallax and that of Sirius~B from Gaia~DR3. G~272-61~B, in the same window as G~272-61~A, has a limit of
$\UsGtwoBUl$\,W. $^{\flat}$\,Coherence below \AwLowCohCut, so that
the limit is individually uncertain.}
\label{tab:coarse}
\footnotesize
\setlength{\tabcolsep}{4pt}
\begin{tabular}{@{}lrrrrrr@{}}
\hline
Star & $d$ & $\nu$ & UL & Width & Band~6 & $q$ \\
 & (pc) & (GHz) & (W) & (GHz) & (GHz) &  \\
\hline
G~272-61~A & 2.72 & 92 & $6.0\times10^{13}$ & 6.90 & 0.00 & 1.00 \\
Proxima Centauri$^{\dagger}$ & 1.30 & 226 & $6.8\times10^{13}$ & 6.92 & 6.92 & 1.00 \\
Sirius~B & 2.67 & 145 & $8.8\times10^{13}$ & 20.49 & 0.00 & 1.00 \\
LSR~J1835+3259 & 5.7 & 90 & $2.1\times10^{14}$ & 6.91 & 0.00 & 1.00 \\
Barnard's Star & 1.83 & 224 & $2.2\times10^{14}$ & 6.93 & 6.92 & 1.00 \\
Wolf~359$^{\ddagger}$ & 2.41 & 224 & $2.6\times10^{14}$ & 6.86 & 6.86 & 1.00 \\
$\gamma$~Lep & 8.9 & 226 & $3.3\times10^{14}$ & 13.69 & 6.88 & 0.50 \\
CD$-$23~14742 & 2.98 & 226 & $3.5\times10^{14}$ & 6.85 & 6.85 & 1.00 \\
$\chi^1$~Ori & 8.7 & 97 & $4.1\times10^{14}$ & 6.80 & 0.00 & 1.00 \\
van Maanen's Star$^{\ddagger\flat}$ & 4.3 & 226 & $4.4\times10^{14}$ & 6.46 & 6.46 & 1.00 \\
Kapteyn's Star & 3.9 & 226 & $6.2\times10^{14}$ & 6.91 & 6.86 & 0.99 \\
Luyten's Star$^{\dagger}$ & 3.8 & 226 & $6.4\times10^{14}$ & 6.67 & 6.62 & 0.99 \\
GJ~674 & 4.6 & 226 & $7.8\times10^{14}$ & 6.92 & 6.60 & 0.95 \\
$\gamma$~Vir & 12.0 & 226 & $9.6\times10^{14}$ & 14.17 & 5.87 & 0.48 \\
LP~349-25 & 14.1 & 90 & $1.0\times10^{15}$ & 6.91 & 0.00 & 0.84 \\
GJ~581 & 6.3 & 226 & $1.4\times10^{15}$ & 6.87 & 0.82 & 0.12 \\
CD$-$38~10980 & 12.9 & 226 & $2.1\times10^{15}$ & 6.83 & 0.01 & 0.00 \\
$\eta$~Cru & 19.7 & 226 & $3.8\times10^{15}$ & 6.53 & 0.00 & 0.00 \\
WD~0346$-$011 & 31.0 & 226 & $8.7\times10^{15}$ & 6.84 & 0.00 & 0.00 \\
WD~2039$-$202$^{\flat}$ & 21.8 & 226 & $8.7\times10^{15}$ & 6.84 & 0.00 & 0.00 \\
HR~2562 & 33.9 & 338 & $1.5\times10^{16}$ & 6.73 & 0.00 & 0.00 \\
2MASS J0524$-$1601 & 31.2 & 336 & $1.6\times10^{16}$ & 4.97 & 0.00 & 0.00 \\
HIP~10679 & 39.6 & 233 & $3.7\times10^{16}$ & 3.24 & 0.00 & 0.00 \\
\hline
$\alpha$~Cen~A & 1.33 & 90 & $1.2\times10^{13}$ & -- & -- & -- \\
$\alpha$~Cen~B & 1.33 & 90 & $1.3\times10^{13}$ & -- & -- & -- \\
Sirius~A & 2.64 & 145 & $7.9\times10^{13}$ & -- & -- & -- \\
Fomalhaut & 7.7 & 350 & $1.1\times10^{15}$ & -- & -- & -- \\
\hline
\end{tabular}
\end{table*}

The median limit of the \PlNSysLim{} fine-channel systems is $\PlMedLim$\,W, about \PwMedOverArecibo{} times the Arecibo EIRP
(Fig.~\ref{fig:limits}) and three times that of the megawatt dish. For \KwBenchFracWord{} of the systems the limit lies below the
EIRP of that dish. At $\epsilon$~Eri such a dish would need only about \JoEeBenchKWRound\,kW to be seen. At $\tau$~Cet, a nearby
Sun-like star with candidate planets, it would also have been found, at frequencies near \ZyTauCetGHz\,GHz. Our best limit for TRAPPIST-1, $\ZsTrappistUlRound\times10^{14}$\,W, comes from
a Band~7 window near \ZsTrappistFreq\,GHz.

\keepheading\subsection{How far the limits can be trusted}\label{sec:trust}

The typical limit is secure, but individual limits are less so. The largest uncertainty is the coherence, the share of a signal that survives
errors in the antenna phases. Even with no loss of coherence at all, the median limit would fall only from $\PlMedLim$ to
$\UhMedFineCone$\,W.

For nearly every fine-channel system we measure the coherence on the phase calibrator and scale it to the star's separation and frequency. Where the
star, or a source in its field, is bright enough to calibrate the phases directly, we can test this. In $\alpha$~Cen~A, $\gamma$~Lep and 51~Eri the
transferred value gave limits that were too high, by factors of \PlTrRatioMin, \PwTrRatioMid{} and \BxCohRatioMax. For these stars we
therefore use the direct value. For $\kappa$~CrB we have only a prediction from the scatter of the calibrator's phases, a method that gave coherences
\ZhPredLowPctLo{} to \ZhPredLowPctHi\,per cent too low in all \ZhPredNWord{} observations where we could test it. Wherever we can check them, then,
the limits err on the high side. None of these tests is in Band~7, however, which sets \YxNFineBandSeven{} of the \YxNFine{} fine-channel limits.

The least secure limits are those of the \MakeLowercase{\UhLowCohNWordCap} systems with a coherence below \AwLowCohCut{} (marked in
Tables~\ref{tab:persys} and~\ref{tab:coarse}), where the correction reaches a factor of \UhMaxCohFactor. The result of Section~\ref{sec:occ} is less
exposed, because most of the systems that dominate it have a coherence above 0.9.

The flux scale has a standard error of about \ZhFluxPctBSixSeven\,per cent in Bands~6 and~7 and half that in Band~3
\citep{ALMAPropGuide,ALMAHandbook}. Our
continuum flux densities of $\tau$~Cet, 61~Vir, $\eta$~Crv and HD~69830 average \BxContMean~$\pm$~\BxContSE{} times the published
values \citep{MacGregor2016,Marino2017a,Marino2017b,Kral2020}, consistent with that scale within about one standard error. If the difference is real, the limits are
about \BxContOffPct{} per cent too low.

\keepheading\subsection{Which transmitters the limits constrain}\label{sec:excl}

The limits apply only to a narrow class of transmitter. It must be beamed at the Earth, which at these frequencies means a narrow
beam pointed at us deliberately or by chance, and it must be on throughout the observation that sets the limit. Its frequency must
fall within the window that sets the star's limit (other windows need more power), and its drift must be nearly constant and within the searched range. It must also lie close
to the star, since a transmitter elsewhere in the beam is seen with a smaller response $R$ and needs roughly UL$/R$ to be detected as
often. Averaged over position angle, the response falls to nine-tenths about a fifth of a beam width from the star. Transmitters
that are intermittent, broadband like the leakage from a whole planet \citep{BRaTs2026}, pointed elsewhere or swept in frequency
faster than our range are not constrained at all.

Most known planets in these systems lie close enough to their stars. Of the \YgNPlanet{} in the NASA Exoplanet Archive
\citep[accessed \YgNeaAccess;][]{Christiansen2025}, \YgNPlanetNinety{} keep at least nine-tenths of the response at their semi-major axes.
Among the others $\beta$~Pic~b keeps \UwBetPicBWord{} of it and $\epsilon$~Eri~b about a third.

Three systems lie in the zone from which the Earth is now seen to transit the Sun \citep{Heller2016,Kaltenegger2021}, van Maanen's
Star (Wolf~28), Wolf~359 and PM~J03433+1958. Only the last has a fine-channel limit, from an observation of about
\YlShortOnSourceMin\,min. \UoHzNSysCap{} systems host a known planet inside the optimistic habitable zone of \citet{Kopparapu2014},
marked in Tables~\ref{tab:persys} and~\ref{tab:coarse}.
\section{Frequency coverage and how common transmitters can be}\label{sec:occ}

\begin{figure*}[t]
\centering
\includegraphics[width=\textwidth]{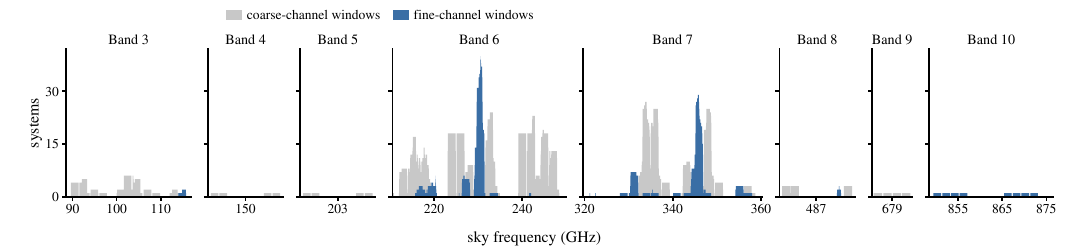}
\caption{Frequency coverage. The number of systems observed at each sky frequency in each ALMA band, with fine-channel windows in
blue and coarse windows in grey. Every window is counted, including those that set no limit, and so are the frequencies of
molecular lines that the limits leave out.}
\label{fig:coverage}
\end{figure*}

We searched only a small part of the spectrum. A typical fine-channel system was searched over \PlCovWidthMed\,GHz, while Band~6
alone spans \PlBSixGHz\,GHz. Most fine-channel windows lie in Bands~6 and~7, crowded around the CO lines that most programmes targeted
(Fig.~\ref{fig:coverage}). Together they cover \JlCovFineGHz\,GHz of sky frequency, but nearly a third of that is in Band~10 and comes from a
single observation of HD~61005. With the coarse windows the median over all
\BlAllNSys{} systems is \UsAllWidthMed\,GHz, most of it searched less deeply.

The injections tell us how likely we were to miss a transmitter. They give, for each system, the chance of recovering a carrier of a given EIRP at
each searched frequency, averaged over the searched drifts. Summed over frequency this is an effective bandwidth. Tables~\ref{tab:persys} and~\ref{tab:coarse}
list it for Band~6, taking only the most sensitive observation at each frequency. Repeated observations add a little more, and the numbers below
include them, holding the carrier at a fixed frequency in the star's frame.

By a detection we mean a peak with $T\ge\QgCleanT$ away from the lines. In a coarse channel such a peak would still need confirming at
higher resolution. Suppose that every system transmits continuously towards the Earth at $10^{15}$\,W, at a random frequency in Band~6. We would then expect about
\UsCombExp{} detections, about three-quarters of them in coarse channels, and we would have seen none at all about \UyOneInTen. We
did see none, since no window reaches $T=\QgCleanT$ away from the lines (Section~\ref{sec:weak}). To exclude such universal
transmission at 95 per cent confidence the power must exceed $\UsPNinetyFive$\,W. The calibration errors of
Section~\ref{sec:trust} are not included. The fine channels alone would say little, with a
\UsFineCombNonePct{} per cent chance of no detection at $10^{15}$\,W.

The constraint comes mainly from the nearest stars. At $10^{15}$\,W only 35 of the \BlAllNSys{} systems contribute, and about half
of the expected detections come from nine of them, led by $\tau$~Cet and $\epsilon$~Eri.

A narrower question is how many of these systems were transmitting within the frequencies that ALMA recorded towards them. For
steady transmitters of $10^{15}$\,W beamed at the Earth, each at a random frequency within that range, the answer is at most 11 per cent, with
95 per cent confidence. This says nothing about transmitters at other frequencies. Since \GwDiscProposalWord{} systems were observed for their discs or for planet formation, it
also describes the sample and not nearby stars in general.

\needspace{\UyNeedLines\baselineskip}\section{Comparison with centimetre searches}\label{sec:discussion}

\subsection{Sensitivity and gain}\label{sec:cm}

\begin{figure}[tb]
\centering
\includegraphics[width=\columnwidth]{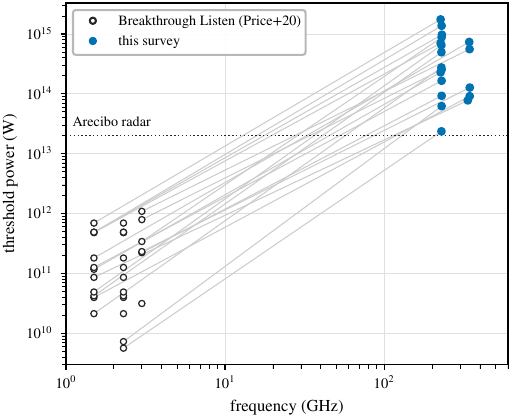}
\caption{The stars shared with \citet{Price2020}, compared at a nominal S/N of \AzBlSnr{} for a steady unresolved carrier. Both sets
of threshold powers count the power left in the peak channel, averaged over the carrier's position within a channel as
\citet{Choza2024} do. Open circles are the Breakthrough Listen thresholds scaled to each star's distance, plotted at 1.5, 2.3 and
3.0\,GHz for the Green Bank L- and S-band and the Parkes 10-cm receivers. Filled circles are our threshold powers. Grey lines join
our point for each of the \AzBlN{} stars to its lowest Breakthrough Listen threshold. The dotted line marks the Arecibo planetary
radar.}
\label{fig:multiband}
\end{figure}

Centimetre searches of the same stars reach far lower powers. For the \AzBlN{} stars shared with Breakthrough Listen
\citep{Price2020}, our thresholds are a median of about \BlBlRatioMed{} times its lowest threshold for each star
(Fig.~\ref{fig:multiband}). Here we compare threshold powers, the EIRP at which a steady carrier at the star just
reaches an S/N of five, counting for both searches the power left in the peak channel. Most of the difference
is channel width. For a carrier narrower than a channel the threshold power scales as the square root of the channel width, and at
our median channel width this accounts for a factor of about \PzBlSqrtChan. Receiver noise, spectral response, collecting area and
integration time make up the rest. The comparison applies to a steady carrier, since Breakthrough Listen's very narrow channels lose
sensitivity faster to a drifting one.

The comparison is in EIRP, which includes the gain of the transmitting dish. At \AzGainRefGHz\,GHz a dish with the same
aperture efficiency as at 3\,GHz has about \BlGainTwoThirty{} times the gain, but its
beam covers a proportionally smaller area of sky and must be pointed more accurately. Our limits also apply at frequencies that no centimetre receiver reaches.

\keepheading\subsection{What to observe next}\label{sec:next}

The coverage of this search grows at no cost, since every new ALMA observation of a nearby star adds to it. A wider instantaneous
bandwidth, as discussed for ALMA in the next decade \citep{Mason2026}, would sample much more of the spectrum in each observation. A
transmitter on an orbiting planet is best tested by several observations spread over a few days. HD~23484, whose one other
observation is shallow, can easily be observed again in Band~6, while the HD~61005 feature lies in Band~10, where a repeat needs the
driest weather. A deeper observation of TWA~3A, resolving the disc in angle and velocity, would show whether the disc emission
accounts for its feature. A dedicated search should choose its targets by distance, known planets and achievable depth, as for
$\alpha$~Cen, $\epsilon$~Eri and $\tau$~Cet.
\needspace{8\baselineskip}\section{Conclusions}\label{sec:conclusions}

We have searched public ALMA observations of \BlAllNSys{} stellar systems within 40\,pc for narrowband signals that drift in frequency.
The answers to our four questions are as follows.

\begin{enumerate}[label=(\roman*),leftmargin=*,itemsep=2pt,topsep=2pt]
\item We found no signal that we can attribute to a transmitter. The brightest features are carbon monoxide, and the feature towards TWA~3A
cannot be told apart from the emission of its disc. At $T\ge\StageNullTrig$ fainter features are as common as on blank sky, and at $T\ge\RqThrH$
slightly more common. Of the six strongest, four did not return in reobservations that would probably have shown a carrier as strong as the
measured peak. One, towards HD~23484, had only an even chance of being seen again, and one, towards HD~61005, has not been observed again.
\item For the \BlFineNSys{} systems with fine-channel limits, the median power at which we recovered \UyNinety{} per cent of injected
carriers, in each system's most sensitive window, was $\PlMedLim$\,W, about \PwMedOverArecibo{} times the EIRP of the Arecibo planetary radar. The limit towards $\epsilon$~Eri is about twice
that EIRP. Those towards $\alpha$~Cen~A and B are below it, but come from coarse channels.
\item We searched parts of ALMA Bands~3--10, with a median of \PlCovWidthMed\,GHz per system with fine channels, and \UsAllWidthMed\,GHz per system when the less
sensitive coarse channels are included, against \PlBSixGHz\,GHz in Band~6 alone. If every system sent a continuous $10^{15}$\,W carrier
towards the Earth at a random Band~6 frequency, we would still have seen none about \UyOneInTen. At 95 per cent confidence the data
rule this out only above $\UsPNinetyFive$\,W, a limit set mainly by the coarse channels and by the nearest stars.
\item For the \AzBlN{} stars shared with Breakthrough Listen, our thresholds for a steady carrier are a median of \BlBlRatioMed{}
times higher, mostly because its channels are far narrower. For a fixed transmitting aperture and efficiency, the on-axis gain at
\AzGainRefGHz\,GHz is about \BlGainTwoThirty{} times that at \UyGainLowGHz\,GHz, and the narrower beam needs correspondingly more
accurate pointing.
\end{enumerate}

ALMA is already sensitive enough to pick up an Arecibo-class beam from $\alpha$~Cen, and comes close to it for $\epsilon$~Eri, but most of the millimetre spectrum of even the nearest stars remains unexplored.
\section*{Acknowledgements}
We thank the principal investigators and teams whose ALMA observations made this work possible. This work has made use of
data from the European Space Agency (ESA) mission {\it Gaia} (\url{https://www.cosmos.esa.int/gaia};
\citealt{GaiaMission2016,GaiaDR3}), processed by the {\it Gaia} Data Processing and Analysis Consortium
(DPAC, \url{https://www.cosmos.esa.int/web/gaia/dpac/consortium}). Funding for the DPAC has been provided by national
institutions, in particular the institutions participating in the {\it Gaia} Multilateral Agreement. It has also made
use of the ESA {\it Hipparcos} mission \citep{vanLeeuwen2007}, the SIMBAD database, operated at CDS, Strasbourg,
France \citep{SIMBAD2000}, the NASA Exoplanet Archive, which is operated by the California Institute of Technology,
under contract with the National Aeronautics and Space Administration under the Exoplanet Exploration Program
\citep{Christiansen2025}, NASA's Astrophysics Data System, the Splatalogue line database \citep{Splatalogue2007} and the
Breakthrough Listen open data archive \citep{Price2020}. The analysis used \textsc{casa} \PzCasaVer{} \citep{CASA2022}, \textsc{numpy} \ZqVerNumpy{} \citep{Harris2020}, \textsc{scipy} \ZqVerScipy{} \citep{Virtanen2020},
\textsc{astropy} \ZqVerAstropy{} \citep{Astropy2022}, \textsc{astroquery} \ZqVerAstroquery{} \citep{Ginsburg2019},
\textsc{pandas} \ZqVerPandas{} and \textsc{matplotlib} \ZqVerMatplotlib{}.

\emph{Use of generative artificial intelligence.} This work used the ASTRA Python framework with AI assistance \citep{White2026ASTRA} for archive retrieval, calibration, the search, the injections
and the statistical tests. The authors designed the analysis, made the scientific decisions and are responsible for the written content. The analysis was tested by recovering synthetic carriers added to the spectra and to the calibrated visibilities, by comparing continuum flux densities with published values, and by running the same search on blank sky and on fields without a nearby star.

\emph{This paper makes use of the following ALMA data:}
{\scriptsize\raggedright%
ADS/JAO.ALMA\#2012.1.00142.S, 2012.1.00198.S, 2012.1.00238.S, 2012.1.00268.S, 2012.1.00385.S, 2012.1.00437.S, 2012.1.00482.S, 2012.1.00993.S, 2013.1.00025.S, 2013.1.00170.S, 2013.1.00359.S, 2013.1.00457.S, 2013.1.00523.S, 2013.1.00588.S, 2013.1.00645.S, 2013.1.01147.S, 2013.1.01214.S, 2015.1.00032.S, 2015.1.00182.S, 2015.1.00307.S, 2015.1.00512.S, 2015.1.00633.S, 2015.1.00783.S, 2015.1.01015.S, 2015.1.01210.S, 2015.1.01260.S, 2016.1.00104.S, 2016.1.00195.S, 2016.1.00358.S, 2016.1.00441.S, 2016.1.00515.S, 2016.1.00637.S, 2016.1.00803.S, 2016.1.00817.S, 2016.1.00843.S, 2016.1.00878.S, 2016.1.00880.S, 2016.1.00907.S, 2016.1.01042.S, 2016.1.01253.S, 2016.2.00015.S, 2016.2.00046.S, 2016.2.00097.S, 2016.2.00134.S, 2016.2.00200.S, 2016.A.00013.S, 2017.1.00002.S, 2017.1.00167.S, 2017.1.00200.S, 2017.1.00215.S, 2017.1.00350.S, 2017.1.00561.S, 2017.1.00594.S, 2017.1.00698.S, 2017.1.00704.S, 2017.1.00786.S, 2017.1.00825.S, 2017.1.00828.S, 2017.1.00986.S, 2017.1.01583.S, 2017.1.01644.S, 2018.1.00045.S, 2018.1.00072.S, 2018.1.00126.S, 2018.1.00242.S, 2018.1.00461.S, 2018.1.00470.S, 2018.1.00503.S, 2018.1.00947.S, 2018.1.01149.S, 2018.1.01545.S, 2018.1.01833.S, 2019.1.00189.S, 2019.1.00696.S, 2019.1.01443.T, 2019.1.01517.S, 2019.1.01603.S, 2019.1.01681.S, 2019.2.00208.S, 2021.1.00485.S, 2021.1.01209.S, 2021.1.01626.S, 2021.2.00005.S, 2021.2.00097.S, 2022.1.00134.S, 2022.1.00338.L, 2022.1.00793.S, 2022.1.01163.S, 2023.1.00390.S, 2023.1.00487.S, 2023.1.00802.S, 2023.1.00937.S, 2023.1.01084.S, 2023.1.01576.S, 2024.1.00165.S, 2024.1.00595.S, 2024.1.00722.S, 2024.1.00835.S, 2024.1.01095.S, 2024.A.00040.S, 2025.A.00032.S. ALMA is a partnership of ESO (representing its member states), NSF (USA) and NINS (Japan), together with NRC (Canada), NSTC and ASIAA (Taiwan), and KASI (Republic of Korea), in cooperation with the Republic of Chile. The Joint ALMA Observatory is operated by ESO, AUI/NRAO and NAOJ.
\par}

\emph{Author contributions.} GJW conceived the survey, defined the sample and led the writing. RD helped develop the pipeline for the retrieval, calibration, search and injection campaigns. Both authors designed the vetting and the statistical tests.

\emph{Funding.} This work received no dedicated funding and used only public archival data.

\emph{Competing interests.} The authors declare no competing interests.

\emph{Data availability.} All observations used here are public in the ALMA Science Archive. The code and the derived data products, including the tables for every window, are deposited at Zenodo at 10.5281/zenodo.25800287. They include everything needed to reproduce the tables and figures: the observations used, the
star positions, the line list, the injected carriers, the inputs of Eq.~(\ref{eq:ul}), the blank-sky counts, the simulated orbits and the complete
list of features.

\space%

\end{document}